\documentclass{article}
\usepackage[labelfont=bf,labelsep=period]{caption}
\usepackage{graphicx}
\usepackage{subcaption}
\usepackage{PRIMEarxiv}
\usepackage{float}
\usepackage{placeins}
\usepackage{natbib}
\usepackage[utf8]{inputenc} 
\usepackage[T1]{fontenc}    
\usepackage{hyperref}       
\usepackage{url}            
\usepackage{booktabs}       
\usepackage{xcolor}         
\usepackage{newunicodechar}
\newunicodechar{，}{,}
\usepackage{multirow}
\usepackage{threeparttable}
\usepackage{amsmath}        
\usepackage{tabularx}
\usepackage{amsfonts}       
\usepackage{nicefrac}       
\usepackage{microtype}      
\usepackage{fancyhdr}       
\usepackage{titlesec}
\usepackage{indentfirst}
\usepackage{cleveref}
\usepackage{amssymb}
\titlespacing*{\section}{0pt}{1.5ex plus 1ex minus .2ex}{1ex}
\titlespacing*{\subsection}{0pt}{1ex plus .5ex minus .2ex}{0.5ex}

\graphicspath{{media/}}

\title{Sudden Stratospheric Warming Dynamics, Predictability, and Downward Coupling in a Global Ensemble AI Weather Model}

\author{Tianyi Xiong$^1$, Haonan Chen$^{1,*}$, Jingyin Tang$^2$, Warwick Norton$^{2}$\\
$^1$Colorado State University, Fort Collins, CO\\
$^2$Nanook Research LLC, Houston, TX\\
$^*$Corresponding author: Haonan Chen (haonan.chen@colostate.edu)
}

\begin{document}
\maketitle

\begin{abstract}
Sudden stratospheric warmings (SSWs) disrupt the wintertime polar vortex and can affect surface weather for several weeks. Although AI weather models now perform well at medium range, recent evaluations show that deterministic medium-range models struggle to reproduce the wave--mean-flow interaction and downward coupling of SSWs. We evaluate CSU-StratCast, an 18-level global ensemble AI weather model spanning 1000--1~hPa and trained on 1979--2017 ERA5 reanalysis without an SSW-specific objective, on all eight post-2017 Northern Hemisphere SSWs (2018--2026) as out-of-sample tests alongside eight training-period events (2004--2013) to verify generalization. Across the eight post-2017 events, CSU-StratCast reproduces vortex reversals up to two weeks ahead, with all six non-marginal events reaching 100\% reversing members at 4-day lead. Free-running forecasts reproduce synoptic 850~K potential-vorticity evolution during both wave-2 splits and wave-1 displacements, close the transformed Eulerian mean momentum balance across 5--100~hPa while matching ERA5's upper-stratospheric residual at 1--2~hPa, generate realistic spontaneous SSWs with top-down easterly descent from 1~hPa, and carry polar-cap anomalies downward into the observed negative North Atlantic Oscillation surface pattern, with no drop in skill relative to the training period. Supplementary stratospheric nudging experiments provide a causal tropospheric control test and confirm a statistically significant surface response, with a coupling efficiency of $\eta = 0.39$. In a member-level case study of the February 2023 major SSW initialized two weeks before onset, reversing and non-reversing members develop the same initial wave-1 buildup over the first eight forecast days, then diverge depending on whether a mid-tropospheric wave-1 dipole sustains upward wave-1 heat flux long enough to trigger top-down reversal from 1~hPa to 10~hPa.
\end{abstract}


\section{Introduction}
\noindent
Sudden stratospheric warmings (SSWs) are major disruptions of the wintertime stratospheric polar vortex, a band of strong westerly winds surrounding the pole. They develop when planetary waves propagating upward from the troposphere interact with the stratospheric mean flow, rapidly decelerating the vortex and producing substantial polar stratospheric warming. During major SSWs, the zonal-mean zonal wind at 60$^{\circ}$N and 10~hPa ($U_{60,10}$) reverses from westerly to easterly \citep{charlton2007ssw,baldwin2021ssw}. These events provide a natural setting for investigating wave--mean-flow interactions and coupling between the stratosphere and troposphere. Their influence also extends beyond the stratosphere: persistent circulation anomalies following SSWs can affect tropospheric circulation and surface weather for several weeks. In the Northern Hemisphere, these anomalies can favor an equatorward shift of the North Atlantic jet and negative phases of the Northern Annular Mode (NAM) and North Atlantic Oscillation (NAO), altering the likelihood of regional cold-air outbreaks \citep{baldwin2021ssw}. This persistence creates opportunities for improved prediction within the subseasonal-to-seasonal (S2S) range, particularly on subseasonal time scales. However, the strength and geographical distribution of surface responses differ substantially among events \citep{davis2022limited}. Realizing this predictability requires forecasting systems to capture vortex disruption, the persistence of lower-stratospheric anomalies, and their subsequent influence on the troposphere.

The predictability of this sequence depends on both the tropospheric wave forcing and the evolving stratospheric response, and it varies substantially among events \citep{chwat2022predictable}. Physics-based numerical weather prediction (NWP) models represent these coupled processes by integrating the governing equations of atmospheric dynamics and thermodynamics, and ensemble prediction systems sample uncertainty in the initial state and model formulation through many perturbed forecasts. The European Centre for Medium-Range Weather Forecasts (ECMWF), for example, runs ensembles to 15 days in the medium range and to 46 days on subseasonal time scales \citep{ecmwfMediumRange,ecmwfForecastRanges}. Such ensembles are the basis for studying SSW predictability, but each member requires a computationally demanding numerical integration.

AI-based weather prediction offers a faster way to generate global atmospheric forecasts. Models such as GraphCast have achieved strong medium-range forecast performance at much lower inference cost than conventional NWP systems \citep{lam2023graphcast}. However, their ability to represent stratospheric processes requires separate assessment. Wu~\citep{wu2026graphcast} found that GraphCast failed to reproduce polar-vortex evolution around the warming events examined, even when initialized four days before onset. Although the model captured aspects of upward-propagating wave activity, its stratospheric zonal-mean meridional circulation $\bar{v}$ was poorly predicted, its transformed Eulerian mean (TEM) momentum budget was deficient, and it failed to sustain the anomalies needed for downward coupling. These findings show why vortex evolution must be evaluated alongside its dynamical drivers.

Recent studies also show progress in AI-based stratospheric forecasting. Tao et al.~\citep{tao2026fmcast} developed FM-Cast, a dedicated flow-matching model for probabilistic forecasts of winter stratospheric circulation, and reported skillful predictions up to 15 days ahead for most of 18 major SSWs between 1998 and 2024. Their experiments with a prescribed, perfect troposphere separated events requiring sustained wave forcing from those governed by an initial trigger and subsequent stratospheric memory. FM-Cast is a regional model of 30--89$^{\circ}$N trained on daily winter data, and it represents the troposphere only through temperature and geopotential height. In a global subseasonal setting, AIFS-SUBS, a model on 18 pressure levels up to 2~hPa, produced SSW frequencies and post-SSW surface impacts similar to those of the ECMWF Integrated Forecasting System and broadly consistent with observations \citep{schloer2026aifssubs}, although the wave forcing and momentum budget behind those events were not examined. At the same time, experiments with emulators of idealized Isca simulations show that low forecast error does not guarantee physically faithful wave--mean-flow interactions \citep{lassen2026isca}.

A remaining question is whether a global ensemble AI weather model, trained without an SSW-specific objective, can represent the full dynamical sequence from upward wave forcing through vortex breakdown to downward coupling. Unlike a regional stratospheric model, a global model must generate tropospheric wave forcing on its own and carry stratospheric anomalies back down to the surface, allowing the entire chain to be tested within one system. Our goal is to determine whether vortex reversals occur through physically consistent wave--mean-flow processes, what separates successful from unsuccessful ensemble members on individual events, and whether the model's troposphere responds causally to stratospheric anomalies.

To investigate these questions, we use Colorado State University Stratosphere foreCast (CSU-StratCast), an 18-level global ensemble AI weather model spanning 1000--1~hPa and adapted from the FuXi U-Transformer architecture \citep{chen2023fuxi}. CSU-StratCast runs on a $0.5^{\circ}$ horizontal grid with two input states and a 6-h forecast step, and is trained on ERA5 reanalysis \citep{hersbach2020era5} from 1979 to 2017 using a multiscale almost-fair continuous ranked probability score (afCRPS) loss. Architectural and training details are provided in Appendix~\ref{app:model}.

In this study, we evaluate CSU-StratCast across the full SSW life cycle, focusing on the eight post-2017 Northern Hemisphere SSWs (2018--2026) that lie strictly outside the 1979--2017 training period in the modern satellite era, together with eight training-period events (2004--2013) to test whether performance carries over to unseen events. Our primary dynamical evidence comes from free-running ensemble forecasts without external forcing, diagnosed at the member level using 850~K potential-vorticity synoptic maps, wave-activity fluxes, TEM momentum budgets with explicit residuals, spontaneously generated model SSWs, upper-stratospheric descent, and downward surface coupling. To complement these free runs with a causal tropospheric control experiment, we also perform stratospheric nudging experiments following the Stratospheric Nudging And Predictable Surface Impacts (SNAPSI) protocol \citep{hitchcock2022snapsi}, documented in Appendix~\ref{app:coupling}. Finally, we examine the 16 February 2023 major SSW at the member level to identify what distinguishes reversing from non-reversing ensemble members initialized two weeks before onset.

\section{Methods}
\label{sec:methods}

\subsection{Model, training, and dataset}
\label{sec:method_model}
\noindent CSU-StratCast is an autoregressive global ensemble model that advances the atmospheric state in 6-h steps on a $0.5^{\circ}$ ($360 \times 720$) grid from two consecutive input states at $t-6$~h and $t$. The network architecture is adapted from the FuXi U-Transformer \citep{chen2023fuxi} with Swin Transformer V2 blocks \citep{liu2022swinv2}, FiLM time conditioning \citep{perez2018film}, and conditional layer normalization for ensemble noise injection. Full architectural specifications, training schedule, and variable lists appear in Appendix~\ref{app:model} (Fig.~\ref{fig:model_structure} and Table~\ref{tab:variables}).

To resolve the stratosphere up to the stratopause, the model uses 18 pressure levels at 1, 2, 5, 10, 20, 50, 100, 150, 200, 250, 300, 400, 500, 600, 700, 850, 925, and 1000~hPa, six of which lie at or above 50~hPa. Each input frame contains 98 atmospheric and surface state channels conservatively remapped from 0.25$^{\circ}$ ERA5 \citep{hersbach2020era5}, consisting of Z, T, U, V, and Q on 18 levels plus 8 single-level fields, along with three static fields for land--sea mask, soil type, and orography, and top-of-atmosphere (TOA) insolation at the input and target times. Of the 98 state channels, 87 are predicted prognostically and 11 are prescribed at each valid time: specific humidity Q at 1--200~hPa is supplied from its training-period daily climatology, which scored better than prognostic upper-level Q, while sea surface temperature (SST) and sea-ice concentration (CI) come from ERA5. Replacing ERA5 SST and CI with persisted initial anomalies leaves medium-range SSW forecasts nearly unchanged. Ensemble spread comes only from independent Gaussian noise draws injected at each 6-h step, so all members of an ensemble share the same initial state and network weights.

The primary model is trained on ERA5 from 1979 to 2017, with 2020 (which had no Northern Hemisphere major SSW) held out for validation and checkpoint selection. Training uses bfloat16 precision with distributed data parallelism (DDP) across four NVIDIA H200 GPUs with a global batch size of 16 and $M=4$ ensemble members. Optimization proceeds in two stages: one-step 6-h pre-training followed by multi-step autoregressive fine-tuning up to six steps (36~h) with stopped intermediate gradients. No SSW-specific loss term or event weighting is used.

The loss function is a multiscale almost-fair continuous ranked probability score (afCRPS) \citep{lang2024aifscrps,ferro2014fair,leutbecher2019ensemble}, computed on large-scale ($w_1=0.7$) and small-scale ($w_2=0.3$) spherical-harmonic bands with Gaussian scale $s=273$~km truncated at wavenumber 179 and weighted by grid-cell area $\omega_{\mathrm{lat}}(h)$; full loss equations are given in Appendix~\ref{app:model}. In the primary 1979--2017 model, all 87 predicted channels receive equal weight, so the 24 stratospheric channels at 50~hPa and above carry 27.6\% of the total loss. We also trained a pressure-weighted version on 1979--2024 ERA5 (weights $p/1000$ floored at 0.2 and normalized to mean 1, placing 11.8\% of the loss at 50~hPa and above), which reproduces comparable SSW skill, indicating that the stratospheric skill does not rely on equal vertical weighting.

\subsection{SSW events and forecast design}
\label{sec:experiments}
\noindent Major SSW onsets are defined following Charlton and Polvani \citep{charlton2007ssw} as the first day between November and March on which daily-mean $U_{60,10}$ becomes easterly, separated by at least 20 consecutive westerly days and followed by at least 10 consecutive westerly days before April 30 to exclude final warmings.

The evaluation focuses on the eight post-2017 Northern Hemisphere SSWs (2018--2026), all outside the 1979--2017 training period: 12 February 2018, 1 January 2019, 5 January 2021, 16 February 2023, 16 January 2024, 4 March 2024, the early-winter marginal reversal of 28 November 2025, and the brief six-day late-winter reversal of 4 March 2026. This set spans wave-2 splits such as February 2018, wave-1 displacements such as January 2021 and February 2023, a same-winter pair in January and March 2024, and marginal or brief reversals in November 2025 and March 2026. To verify that the model learns SSW dynamics and generalizes beyond its training record, we also evaluate a balanced control set of the eight most recent post-2000 SSWs inside the training period: 5 January 2004, 21 January 2006, 24 February 2007, 22 February 2008, 24 January 2009, 9 February 2010, 24 March 2010, and 6 January 2013.

All forecasts start from ERA5 at 00~UTC (Table~\ref{tab:experiments}). For initialized SSW forecasts with 20 members, each event starts 14, 9, and 4 days before onset for 20-day runs and on the onset day for 39-day runs, along with additional 20-day runs initialized 39, 34, 29, 24, 19, and 1 days before onset to sample pre-onset lagged correlations. Thirteen normal-winter 39-day forecasts per period, started on December 2, January 12, and February 20 in winters where ERA5 $U_{60,10}$ stays westerly throughout, are included alongside the pre-onset SSW runs in the lagged heat-flux correlations and the spontaneous model-SSW pool. As a global-domain check, we also run the September 2002 Southern Hemisphere (SH) major SSW from the training period and the same calendar dates in September 2025 as an unseen null case with no SSW; the resulting Southern Hemisphere forecasts are documented in Appendix~\ref{app:reversal} (Fig.~\ref{fig:appB_sh}).

As supplementary causal control experiments in Appendix~\ref{app:coupling}, stratospheric nudging follows the SNAPSI protocol \citep{hitchcock2022snapsi}. Each case uses three paired 50-member ensembles of 45 days sharing the same noise streams and started $\sim$18 days before onset while the stratosphere is still undisturbed: a free forecast, a nudged run, and a control run. In the nudged run, zonal-mean U, T, and Z at 1--50~hPa are relaxed every 6~h toward ERA5 zonal means with a 6-h relaxation time scale, $\bar{x} \leftarrow \bar{x} + (1 - e^{-1})(\bar{X}_{\mathrm{ref}} - \bar{x})$. In the control run, the same levels are relaxed toward a 30-day smoothed 1979--2019 ERA5 climatology that is blended from the observed initial state over the first $\Delta t = 5$~days via $w = \sin^2(\pi t / 2\Delta t)$. Z is nudged alongside U and T to preserve hydrostatic balance, while eddy fields and all levels at 100~hPa and below evolve freely. Primary $\sim$$-18$-day runs cover all eight training events, all eight unseen Northern Hemisphere events, and the unseen September 2019 Southern Hemisphere SNAPSI warming, giving nine unseen cases in total. For five unseen cases, namely February 2018, January 2019, September 2019 SH, November 2025, and March 2026, we also run a second initialization closer to or shortly after onset to test sensitivity to start date (Fig.~\ref{fig:appE_eta}a). These follow the official second SNAPSI start dates for the 2018--2019 cases, spanning $-4$ to $+13$~days relative to onset or peak warming, and $-4$~days for the 2025--2026 cases.

\begin{table}[t]
\centering
\caption{Summary of CSU-StratCast forecast experiments. Initializations are given in days relative to observed onset except for normal winters. All forecasts start from ERA5 at 00~UTC.}
\label{tab:experiments}
\small
\begin{threeparttable}
\begin{tabular}{lllccc}
\toprule
 & & & & \multicolumn{2}{c}{Number of cases} \\
\cmidrule(lr){5-6}
Experiment & Initialization & Length (d) & Members & Training (2004--2013) & Unseen (2018--2026) \\
\midrule
SSW forecasts & $-14$, $-9$, $-4$ & 20 & 20 & 8 & 8 \\
 & onset & 39 & 20 & 8 & 8 \\
 & $-39$, $-34$, $-29$, $-24$, $-19$, $-1$ & 20 & 20 & 8 & 8 \\
\addlinespace
Normal winters & Dec 2, Jan 12, Feb 20\tnote{a} & 39 & 20 & 13 & 13\tnote{b} \\
\addlinespace
Southern Hemisphere & $-14$, $-9$, $-4$; onset & 20; 39 & 20 & 1 (2002) & 1 (2025)\tnote{c} \\
\addlinespace
Stratospheric nudging & $-18$\tnote{d} & 45 & $3 \times 50$\tnote{e} & 8 & 9\tnote{f} \\
\bottomrule
\end{tabular}
\begin{tablenotes}[flushleft]
\footnotesize
\item[a] Start dates on which ERA5 $U_{60,10}$ remains westerly over the full 39-day window, matched by calendar-month composition (5 in Dec, 4 in Jan, 4 in Feb).
\item[b] Fifteen normal-winter starts are available in 2017--2026 (including 2017-12-02); 13 post-2017 non-SSW starts match the training-period composition in coupling composites.
\item[c] No SSW occurred in September 2025; forecasts use the 2002 calendar dates as a null test.
\item[d] Primary runs start on the first SNAPSI initialization dates for 2018-02, 2019-01, and 2019-09 (18--20 days before onset) and 18 days before onset for all other events. Five unseen cases (2018-02, 2019-01, 2019-09 SH, 2025-11, and 2026-03) also have a second, later initialization closer to or shortly after onset (crosses in Fig.~\ref{fig:appE_eta}a).
\item[e] Paired free, nudged, and control ensembles of 50 members each.
\item[f] The eight unseen 2018--2026 Northern Hemisphere SSWs plus the September 2019 Southern Hemisphere SNAPSI warming.
\end{tablenotes}
\end{threeparttable}
\end{table}

\subsection{Diagnostics}
\label{sec:diagnostics}
\noindent All diagnostics are computed for each individual ensemble member before compositing, preventing ensemble averaging from mixing reversing and non-reversing trajectories. Anomalies are defined relative to a smoothed daily 1979--2019 ERA5 climatology.

\paragraph{Vortex reversal and 850~K potential vorticity.} For event $e$ and lead $\tau$, the reversing fraction $R_e(\tau)$ is the proportion of the $M=20$ members whose daily-mean $U_{60,10}$ drops below 0~m~s$^{-1}$ within $\pm 5$~days of the observed onset $t_e$; group means $\overline{R}(\tau)$ weight all events equally. Onset error is the difference between a member's first easterly day and $t_e$. To assess synoptic vortex breakdown during split and displacement warmings, we compute three-dimensional Ertel potential vorticity (PV) from 1--50~hPa temperature and horizontal winds on a 50-km North Polar Stereographic grid, using the exact map scale factor $m = 2/(1+\sin\phi)$ to avoid the latitude--longitude pole singularity, and interpolate vertically in $\ln\theta$ to the 850~K isentropic surface. Because spatial derivatives amplify grid-scale noise, identical isotropic 150-km Gaussian smoothing is applied to the input winds and temperature in both ERA5 and CSU-StratCast prior to computing PV.

\paragraph{Wave forcing and TEM momentum budget.} The polar-vortex momentum balance is diagnosed with the quasi-geostrophic (QG) TEM zonal momentum equation \citep{andrews1987middle},
\begin{equation}
\frac{\partial \bar{u}}{\partial t} = f\bar{v}^{*} + \frac{1}{a\cos\phi}\nabla\cdot\mathbf{F} + \bar{X},
\qquad
\bar{v}^{*} = \bar{v} - \frac{\partial}{\partial p}\left(\frac{\overline{v'\theta'}}{\partial\bar{\theta}/\partial p}\right),
\label{eq:tem}
\end{equation}
with Eliassen--Palm (EP) flux $\mathbf{F} = \left(-a\cos\phi\,\overline{u'v'},\; a\cos\phi\,f\,\overline{v'\theta'}/(\partial\bar{\theta}/\partial p)\right)$ \citep{edmon1980ep}, which requires no vertical velocity. Both the EP-flux divergence (EPFD), hereafter also called EP-flux forcing, and the Coriolis torque $f\bar{v}^{*}$ are smoothed with a $5^{\circ}$ latitudinal running mean before evaluating latitude--pressure sections and the budget residual $\bar{X} = \partial\bar{u}/\partial t - \left(f\bar{v}^{*} + (a\cos\phi)^{-1}\nabla\cdot\mathbf{F}\right)$. Pattern correlations and amplitude ratios are scored over 40--85$^{\circ}$N and 5--100~hPa, where the QG TEM budget closes on the 18 pressure levels; the 1--2~hPa levels are retained in the cross-sections to inspect the upper-stratospheric residual arising from omitted non-QG terms and unresolved gravity-wave drag. Budgets are evaluated in three windows: Window~A covers week~1 of $-4$-day forecasts (days $-3$ to $+3$ relative to onset), while Windows~B and C cover weeks~1 and 2 of $-14$-day forecasts (days $-13$ to $-7$ and $-6$ to $0$). Upward wave forcing is diagnosed via the 45--75$^{\circ}$N eddy heat flux $\overline{v'T'}$ for total flow and zonal wavenumbers 1--3 at 100 and 500~hPa, together with its model-to-ERA5 ratio, dominant zonal wavenumber, and 500-to-100~hPa lagged correlation.

\paragraph{Within-ensemble attribution and spontaneous model SSWs.} Because members of a single ensemble share identical initial conditions, comparing reversing members that turn easterly within a stricter $\pm 3$-day window around $t_e$ against non-reversing members within the same forecast, requiring at least three members per group, forms a controlled experiment on what decides vortex breakdown inside the model. We also regress each member's 10-day wind change, $U^{(m)}_{60,10}(11) - U^{(m)}_{60,10}(1)$, on its mean 100~hPa heat flux over days 1--10 \citep{polvani2004upward} and compare the slope against all December--February (DJF) 10-day windows in 1979/80--2023/24 ERA5. Independently of observed dates, every free-forecast member whose $U_{60,10}$ first reverses on forecast day 5 or later between November and March is cataloged as a \textit{model SSW} and composited around its own onset; split versus displacement morphology is classified using the 30.2~km 10~hPa geopotential-height contour area-ratio threshold of 25\% \citep{seviour2013split}.

\paragraph{Downward coupling and generalization test.} Downward coupling is quantified by the standardized polar-cap geopotential-height anomaly $\hat{Z}(p,t)$ over 60--90$^{\circ}$N, or 60--90$^{\circ}$S for Southern Hemisphere events, where positive anomalies correspond to the negative phase of the NAM, together with mean sea-level pressure anomalies averaged over days $+5$ to $+25$ after spontaneous model SSWs. In SNAPSI nudging experiments, the causal stratospheric influence is isolated by nudged minus control ensemble means over days 15--44, yielding the imposed lower-stratospheric signal $\Delta Z_{100,i}$ and forced surface response $\Delta Z_{1000,i}$ for each event $i$. Group coupling efficiency is the zero-intercept slope $\eta = \sum_i \Delta Z_{1000,i}\Delta Z_{100,i} / \sum_i (\Delta Z_{100,i})^2$. Individual-event differences between the 50 nudged and 50 control members are tested with a two-sample $t$-test, and composite significance across events is tested with a one-sample $t$-test. Finally, consistency between the eight training-period and eight unseen events is evaluated using a 20,000-iteration two-sample permutation test, applied on a log scale for heat-flux ratios, to check whether the observed group difference lies within the 5--95\% sampling range.

\section{Results}
\label{sec:results}

\subsection{Overall predictability and wave--mean-flow dynamics (2018--2026)}
\label{sec:res_overall_dyn}
\begin{figure*}[!htbp]
\centerline{\includegraphics[width=1\textwidth]{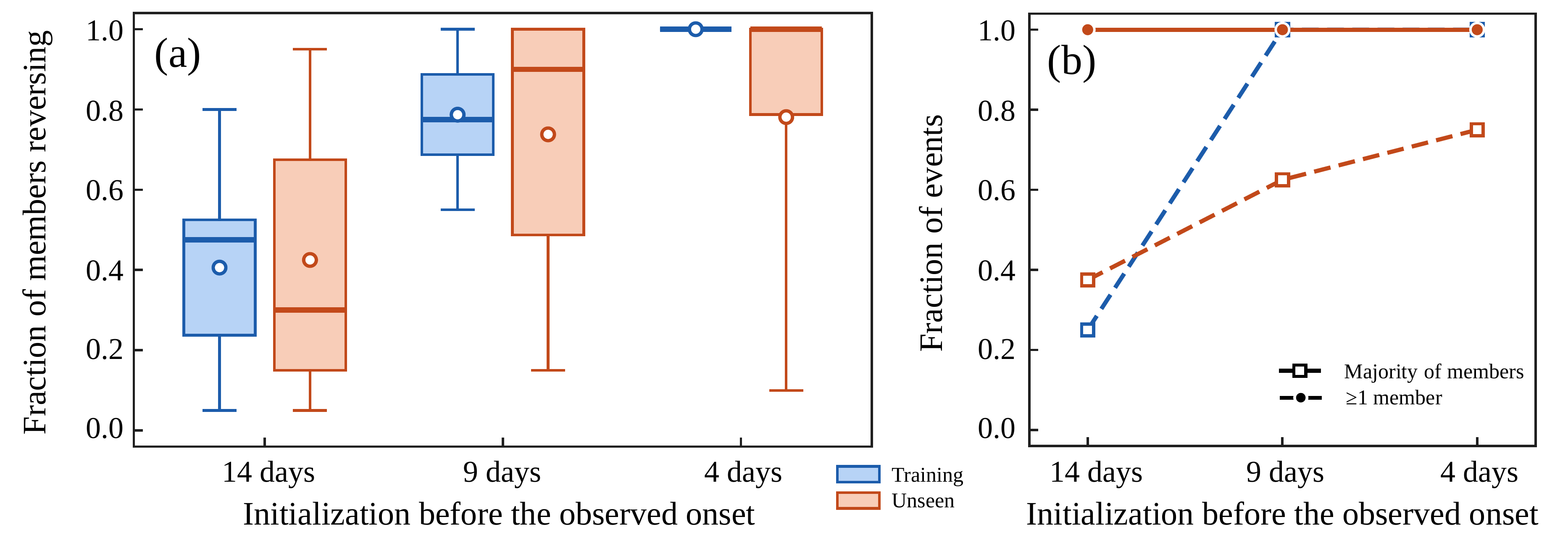}}
\caption{Vortex reversal skill across leads ($-14$, $-9$, and $-4$~days) for the 8 training (2004--2013) and 8 out-of-sample (2018--2026) SSWs (20 members per forecast). A member reverses if daily-mean $U_{60,10} < 0$~m~s$^{-1}$ within $\pm 5$~days of observed onset. (a) Per-event reversing fraction (box: quartiles; whiskers: min--max; line: median; dot: mean). (b) Fraction of events with $\ge 1$ reversing member (solid) and a strict majority ($> 50\%$, $\ge 11$ of 20 members) reversing (dashed).}
\label{fig:reversal}
\end{figure*}

\noindent Fig.~\ref{fig:reversal} summarizes vortex reversal skill across initialization leads for the post-2017 SSWs alongside the training-period control set, with the group metrics listed in Table~\ref{tab:consistency}. Even two weeks before onset, every unseen event already produces reversing members (Fig.~\ref{fig:reversal}b), and ensemble agreement climbs steadily as lead time shortens (Fig.~\ref{fig:reversal}a). Four days before onset, every non-marginal post-2017 event achieves unanimous ensemble reversal with onset timing accurate to within a day. The lower post-2017 mean at $-4$~days reflects two marginal events in which observed $U_{60,10}$ only briefly crossed zero in ERA5: 16 January 2024 and 28 November 2025.

The wide spread across events at two-week lead reflects when tropospheric wave forcing develops, as seen in the individual forecast trajectories in Appendix~\ref{app:reversal} (Fig.~\ref{fig:appB_u1060}a--i). Events with strong wave-1 activity already underway two weeks ahead, such as 1 January 2019 and 4 March 2024, reach near-unanimous reversal even from $-14$~days. By contrast, events driven by a late wave burst, such as the February 2018 wave-2 split where upward wave activity stays weak through the first week before surging in the second, begin with broad ensemble spread and collapse onto the observed reversal only at shorter lead. As a global-domain check in the Southern Hemisphere (Appendix~\ref{app:reversal}, Fig.~\ref{fig:appB_sh}a--h), the ensemble captures the September 2002 major SSW cleanly by 4-day lead while producing no false reversals on the same calendar dates in 2025.

\begin{figure*}[p]
\centerline{\includegraphics[height=0.80\textheight]{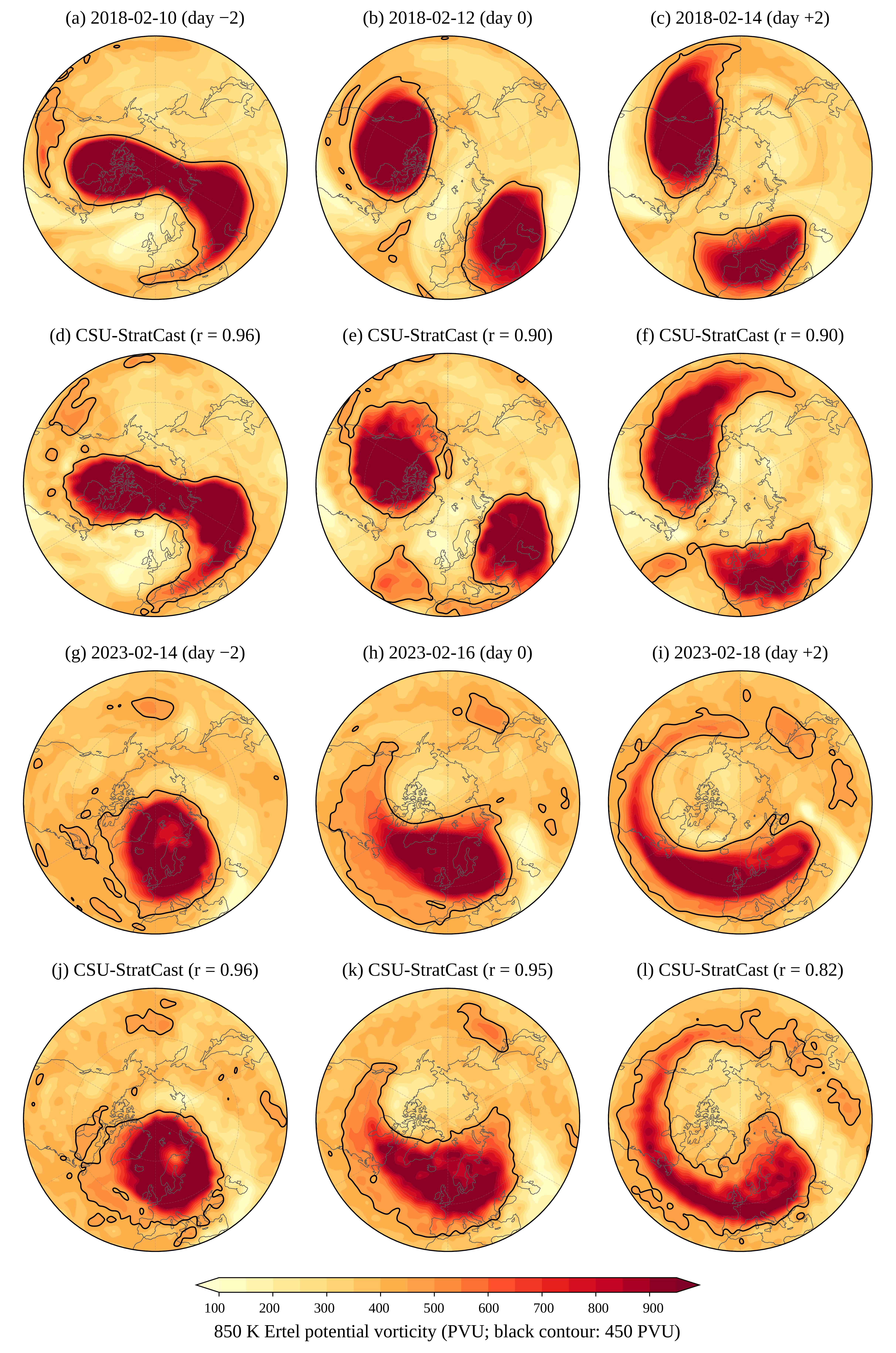}}
\caption{Synoptic 850~K Ertel potential vorticity (PVU; black contour marks 450~PVU; 150-km isotropic Gaussian smoothing applied identically to ERA5 and CSU-StratCast) in $-4$-day free forecasts (member~0) for two out-of-sample SSWs at days $-2$, $0$, and $+2$ relative to onset. (a--c) ERA5 and (d--f) CSU-StratCast for the 12 February 2018 wave-2 split (initialized 8 February 2018). (g--i) ERA5 and (j--l) CSU-StratCast for the 16 February 2023 wave-1 displacement (initialized 12 February 2023). Panel titles give area-weighted pattern correlations $r$ over 30--90$^{\circ}$N.}
\label{fig:pv850}
\end{figure*}

To examine synoptic vortex geometry during breakdown, Fig.~\ref{fig:pv850} compares 850~K Ertel potential vorticity (PV) in member~0 of the $-4$-day free forecasts against ERA5 for two canonical post-2017 events. In the February 2018 wave-2 split (Fig.~\ref{fig:pv850}a--f), CSU-StratCast follows the vortex as it stretches across North America and Eurasia, pinches into two distinct daughter vortices on onset day, and keeps both lobes separated two days later. In the February 2023 wave-1 displacement (Fig.~\ref{fig:pv850}g--l), the model shifts the vortex off the pole over northern Eurasia, reproduces the crescent-shaped anticyclonic wave breaking at onset, and retains the long PV filament wrapping around the polar anticyclone afterward. Pattern correlations remain at or above 0.90 through onset in both cases and stay above 0.80 even as fine filaments develop, with exact per-panel values reported in Fig.~\ref{fig:pv850}.

\begin{figure*}[p]
\centering
\includegraphics[height=0.40\textheight]{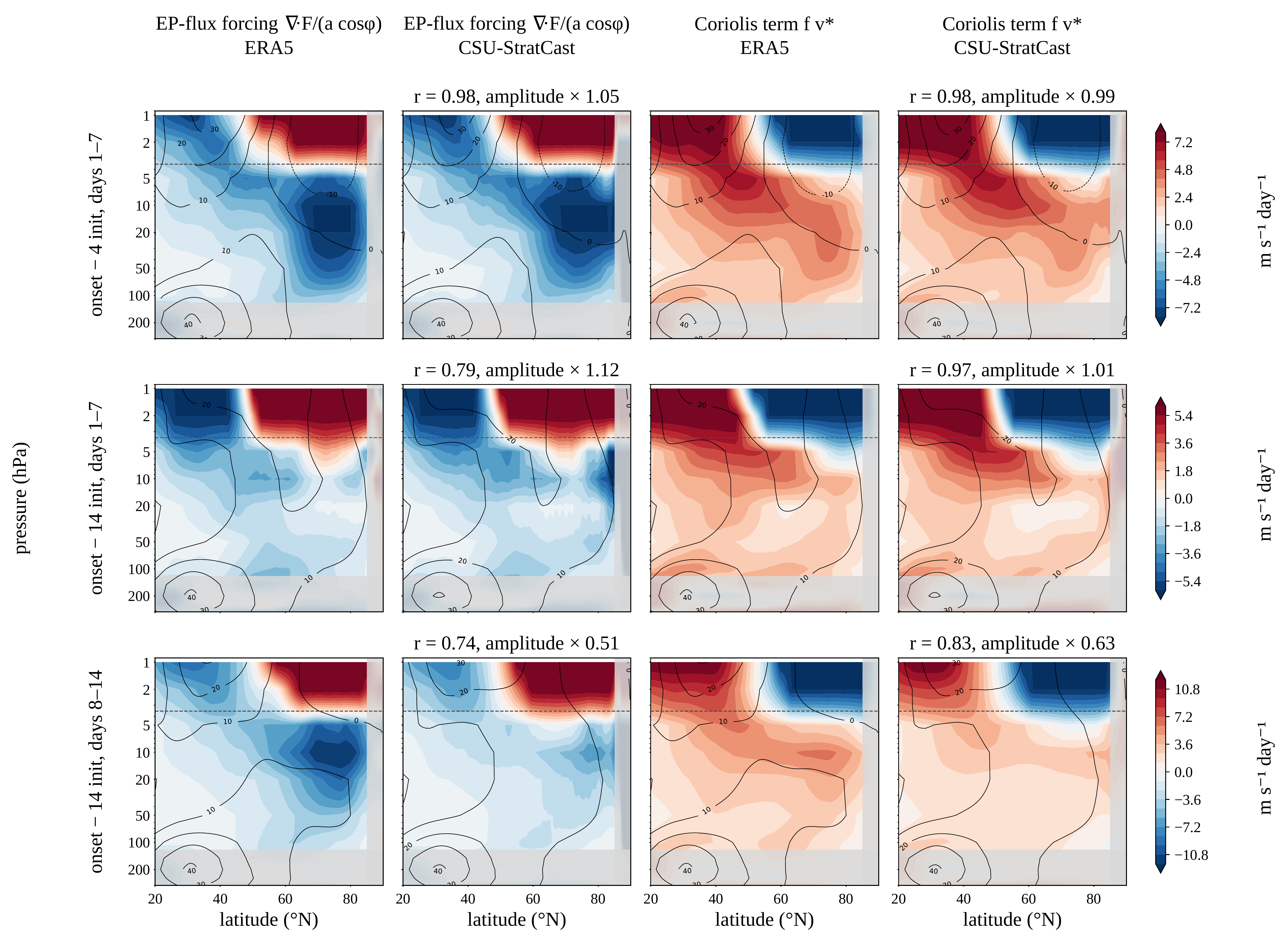}\\[1.6em]
\includegraphics[height=0.40\textheight]{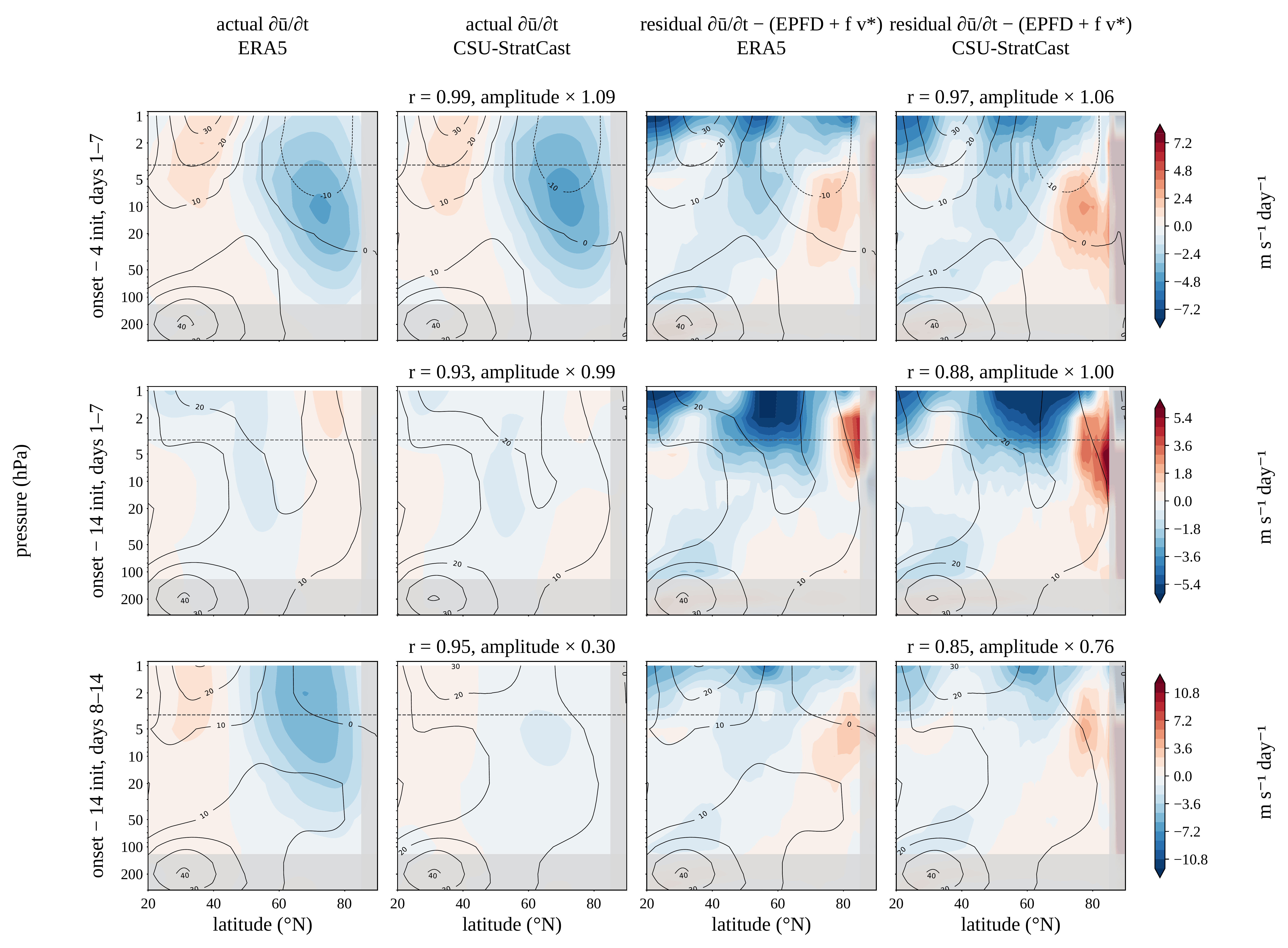}
\caption{Composite QG TEM zonal-momentum budget for the 8 out-of-sample 2018--2026 SSWs. Top block: $5^{\circ}$-smoothed EP-flux divergence (left column pair) and Coriolis torque $f\bar{v}^{*}$ (right column pair); bottom block: zonal-wind tendency $\partial\bar{u}/\partial t$ (left column pair) and budget residual $\partial\bar{u}/\partial t - (\text{EPFD} + f\bar{v}^{*})$ (right column pair). Within each column pair, ERA5 is on the left and CSU-StratCast on the right; rows from top to bottom show Window~A ($-4$~d init, forecast days 1--7, onset days $-3$ to $+3$), Window~B ($-14$~d init, forecast days 1--7, onset days $-13$ to $-7$), and Window~C ($-14$~d init, forecast days 8--14, onset days $-6$ to $0$). Panel headers report pattern correlation $r$ and RMS amplitude ratio over 40--85$^{\circ}$N, 5--100~hPa; contours show $\bar{u}$ (10~m~s$^{-1}$ interval, easterlies dashed); the horizontal dashed line at 3.5~hPa separates 1--2~hPa, and grey bands mark levels below 100~hPa and latitudes poleward of 85$^{\circ}$N.}
\label{fig:tem}
\end{figure*}

Fig.~\ref{fig:tem} evaluates the wave--mean-flow balance behind vortex deceleration using the composite QG TEM zonal-momentum budget and its residual $\bar{X} = \partial\bar{u}/\partial t - \left(f\bar{v}^{*} + (a\cos\phi)^{-1}\nabla\cdot\mathbf{F}\right)$ across the eight post-2017 SSWs, with pattern correlations and amplitude ratios given above each panel. During the onset week of $-4$-day forecasts (Window~A), CSU-StratCast closely reproduces the observed stratospheric balance: EP-flux convergence decelerates the high-latitude vortex poleward of 50$^{\circ}$N, the residual-circulation Coriolis torque $f\bar{v}^{*}$ cancels roughly 70\% of this wave drag, and the resulting net deceleration matches ERA5 in both structure and amplitude. Across 5--100~hPa, the budget residual remains small in both ERA5 and CSU-StratCast, confirming that the QG TEM equation closes well below 2~hPa, and the model even mirrors the spatial structure of this modest residual across all three windows.

Above the 3.5~hPa dashed line at 1--2~hPa, both ERA5 and CSU-StratCast develop a coherent negative residual across the winter stratopause jet. Checking the February 2023 and January 2024 events with 37-level ERA5 vertical velocity $\omega$ and ERA5 model-level parameterized zonal-wind drag (mean eastward wind tendency due to parameterizations, combining orographic and non-orographic gravity-wave drag with vertical diffusion) shows that this QG TEM residual combines omitted non-QG primitive-equation terms, mainly vertical eddy momentum-flux convergence $-\partial\overline{u'\omega'}/\partial p$ and nonlinear advection, with parameterized gravity-wave drag at 1--2~hPa. CSU-StratCast reproduces this combined residual without predicting $\omega$ or explicitly parameterizing subgrid drag. Lower in the column, 100~hPa eddy heat flux agrees closely with ERA5 in Windows~A and B and identifies the dominant zonal wavenumber in every post-2017 event (Table~\ref{tab:consistency}), while lagged 500-to-100~hPa correlations in Appendix~\ref{app:tem} (Fig.~\ref{fig:appC_hf}a--d) confirm realistic upward wave propagation timing.

In the second week of $-14$-day forecasts (Window~C), composite EP-flux convergence and net deceleration are noticeably weaker than in ERA5 even though their spatial structure stays intact (Fig.~\ref{fig:tem}). This attenuation comes from averaging across ensemble members that generate the second-week wave pulse and members that do not.

\begin{figure*}[!htbp]
\centerline{\includegraphics[width=1\textwidth]{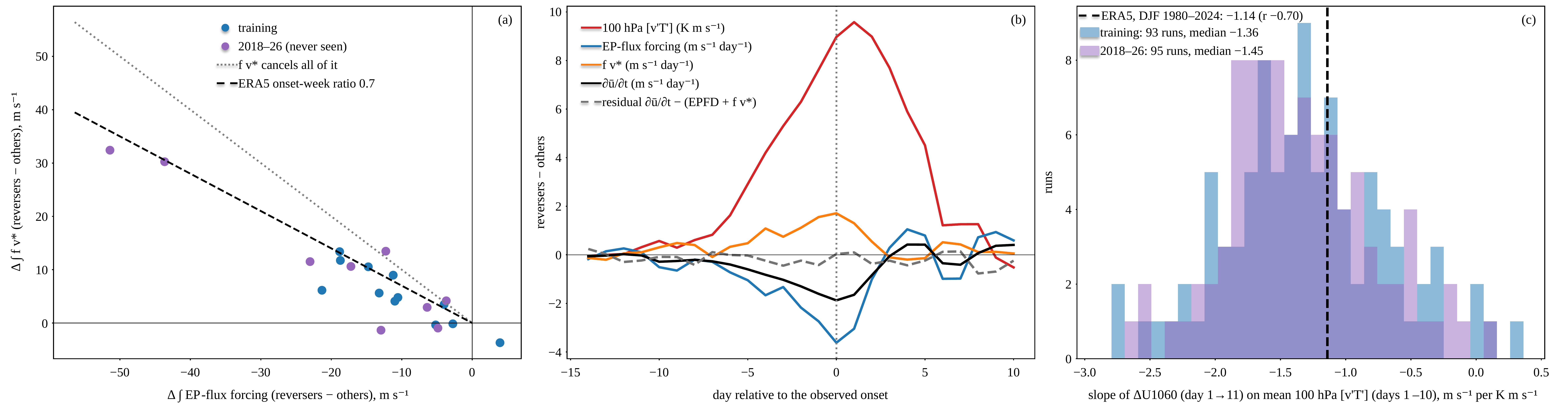}}
\caption{Within-ensemble dynamical attribution for identical initial conditions, separating reversing (easterly within $\pm 3$~days of onset) from non-reversing members. (a) Accumulated 10~hPa (50--80$^{\circ}$N) EP-flux forcing versus Coriolis-torque differences (reversing minus non-reversing) across 21 split $-14$ and $-9$~d forecasts ($\ge 3$ members per group). (b) Daily evolution of reversing-minus-non-reversing 100~hPa eddy heat flux and 10~hPa TEM terms, including the budget residual (dashed grey). (c) Within-ensemble Polvani--Waugh regression slopes ($U_{60,10}$ change over days 1--11 on mean 100~hPa heat flux over days 1--10) compared with ERA5 DJF windows.}
\label{fig:ensemble}
\end{figure*}

Separating reversing from non-reversing members within individual ensembles starting from identical initial conditions confirms this explanation (Fig.~\ref{fig:ensemble}). Across nearly every split $-14$ and $-9$-day forecast in both periods, reversing members experience stronger upward 100~hPa heat flux and stronger accumulated EP-flux convergence than non-reversing members (Fig.~\ref{fig:ensemble}a). The residual circulation offsets just over half of the extra wave drag, leaving stronger net deceleration in the reversing group. In time (Fig.~\ref{fig:ensemble}b), the two groups diverge roughly a week before onset through a burst of upward heat flux followed closely by EP-flux convergence and vortex deceleration; once easterlies form, upward wave propagation shuts off and the heat-flux difference reverses sign. Throughout this divergence, the budget residual difference stays near zero, confirming that resolved wave drag and residual circulation govern whether an individual member breaks down the vortex. Across all forecasts, the member-level sensitivity of 10-day wind change to 100~hPa heat flux closely follows the observed Polvani--Waugh relationship in both training and post-2017 winters (Fig.~\ref{fig:ensemble}c).

\subsection{Spontaneous SSWs, free-running downward coupling, and generalization}
\label{sec:res_coupling_gen}
\begin{figure*}[!htbp]
\centerline{\includegraphics[width=1\textwidth]{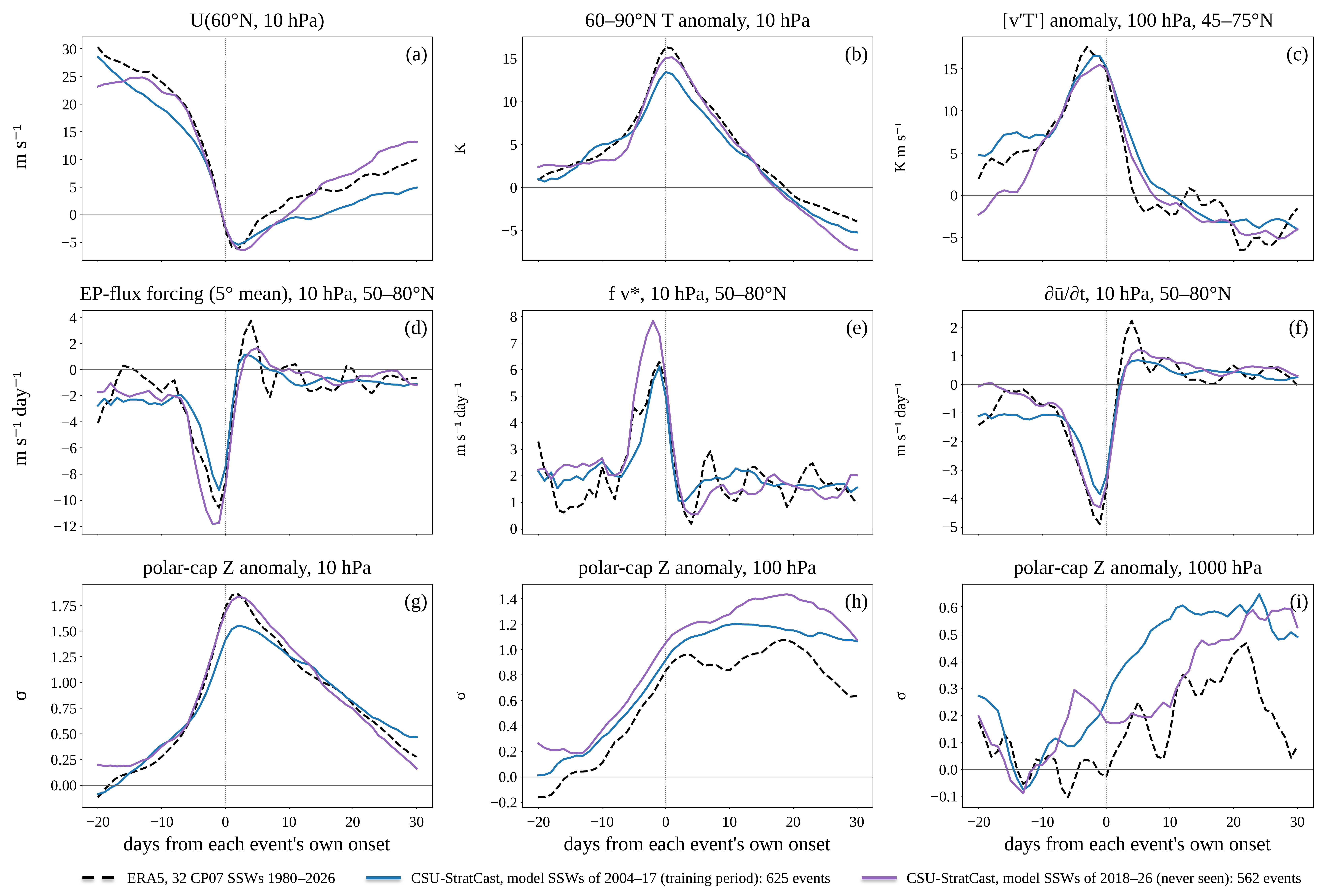}}
\caption{Composite life cycle of spontaneous model SSWs (first $U_{60,10} < 0$ on forecast day 5 or later) aligned on each event's own onset (day 0), compared with ERA5 SSWs (anomalies relative to 1979--2019 daily climatology). (a) $U_{60,10}$, (b) 10~hPa polar-cap temperature anomaly, and (c) 100~hPa eddy heat-flux anomaly; 10~hPa TEM terms: (d) EP-flux forcing, (e) $f\bar{v}^{*}$, and (f) $\partial\bar{u}/\partial t$; standardized polar-cap geopotential-height anomalies $\hat{Z}$ at (g) 10, (h) 100, and (i) 1000~hPa.}
\label{fig:own_ssw}
\end{figure*}

\noindent Free-running integrations test whether CSU-StratCast reproduces internal SSW dynamics and stratosphere--troposphere coupling under unforced evolution. Fig.~\ref{fig:own_ssw} composites hundreds of spontaneous model SSWs occurring on forecast day~5 or later around each member's own onset, comparing both the training and post-2017 forecast pools against observed ERA5 SSWs since 1980. Across Fig.~\ref{fig:own_ssw}a--c, both model periods replicate the observed breakdown sequence: 100~hPa eddy heat flux builds over the 10 days before onset and drops below normal once easterlies block further upward wave propagation, while $U_{60,10}$ decelerates sharply into easterlies and 10~hPa polar-cap temperatures jump rapidly before cooling radiatively over the following month. Roughly one third of these spontaneous warmings classify as vortex splits, matching the observed ERA5 split fraction (Appendix~\ref{app:own}).

The dynamical balance and vertical coupling of these spontaneous events also match observations closely. At 10~hPa (Fig.~\ref{fig:own_ssw}d--f), strong pre-onset EP-flux drag is opposed in phase by a surge in $f\bar{v}^{*}$, leaving sharp deceleration prior to day~0 followed by a rapid transition to weak westerly recovery. Downward propagation of polar-cap geopotential-height anomalies unfolds on realistic time scales (Fig.~\ref{fig:own_ssw}g--i): the 10~hPa anomaly peaks immediately after onset and decays over the next month, the 100~hPa anomaly builds more slowly as a persistent lower-stratospheric reservoir, and a positive 1000~hPa anomaly (negative NAM) emerges after onset and persists for several weeks. Compared with ERA5, the model curves decay slightly more slowly at 100 and 1000~hPa late in the recovery, reflecting a somewhat more persistent lower-stratospheric anomaly. Restricting the composite to spontaneous SSWs starting on forecast day~15 or later, far from the initial state, leaves every stage of this life cycle intact (Appendix~\ref{app:own}, Fig.~\ref{fig:appD_day15}a--i).

\begin{figure*}[!htbp]
\centerline{\includegraphics[width=0.82\textwidth]{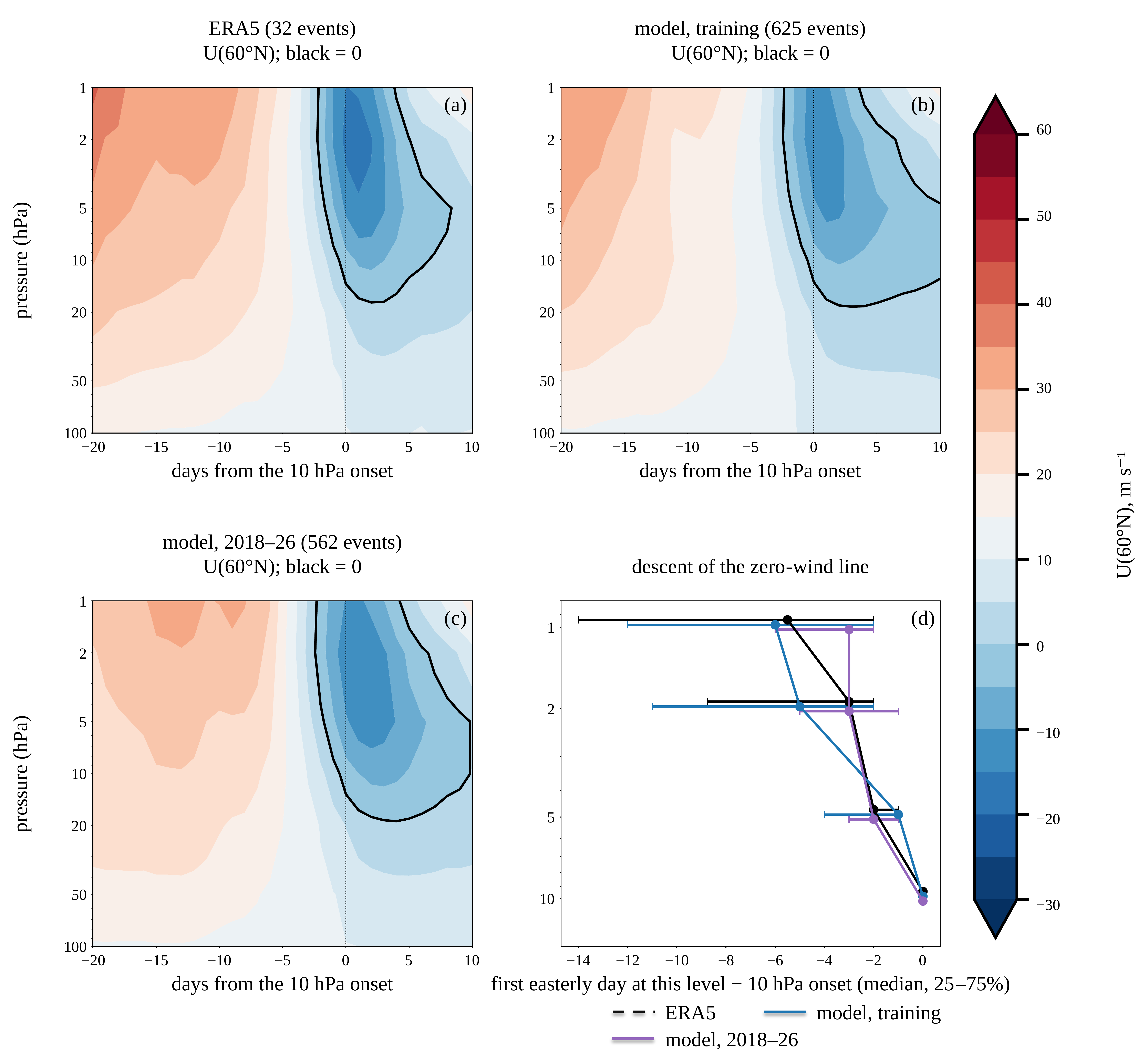}}
\caption{Top-down descent of stratospheric easterlies around each SSW's 10~hPa onset (day~0). Composite zonal-mean zonal wind $U(60^{\circ}\text{N})$ (shading; solid black contour marks $0$~m~s$^{-1}$) for (a) ERA5 (32 events), (b) CSU-StratCast training-period model SSWs (625 events), and (c) 2018--2026 unseen model SSWs (562 events). (d) Median and interquartile range of the first easterly day at 1, 2, 5, and 10~hPa relative to 10~hPa onset.}
\label{fig:upper_descent}
\end{figure*}

In the vertical plane, spontaneous model SSWs also reproduce the observed top-down progression of the wind reversal across 1--100~hPa (Fig.~\ref{fig:upper_descent}). In both training and post-2017 composites (Fig.~\ref{fig:upper_descent}b,c), easterlies appear first near the stratopause and descend into the middle stratosphere along the same vertical tilt and depth as the ERA5 zero-wind line (Fig.~\ref{fig:upper_descent}a). Across levels (Fig.~\ref{fig:upper_descent}d), the median lead of 1~hPa easterlies ahead of 10~hPa onset in the two model periods closely brackets the observed ERA5 lead.

\begin{figure*}[!htbp]
\centerline{\includegraphics[width=1\textwidth]{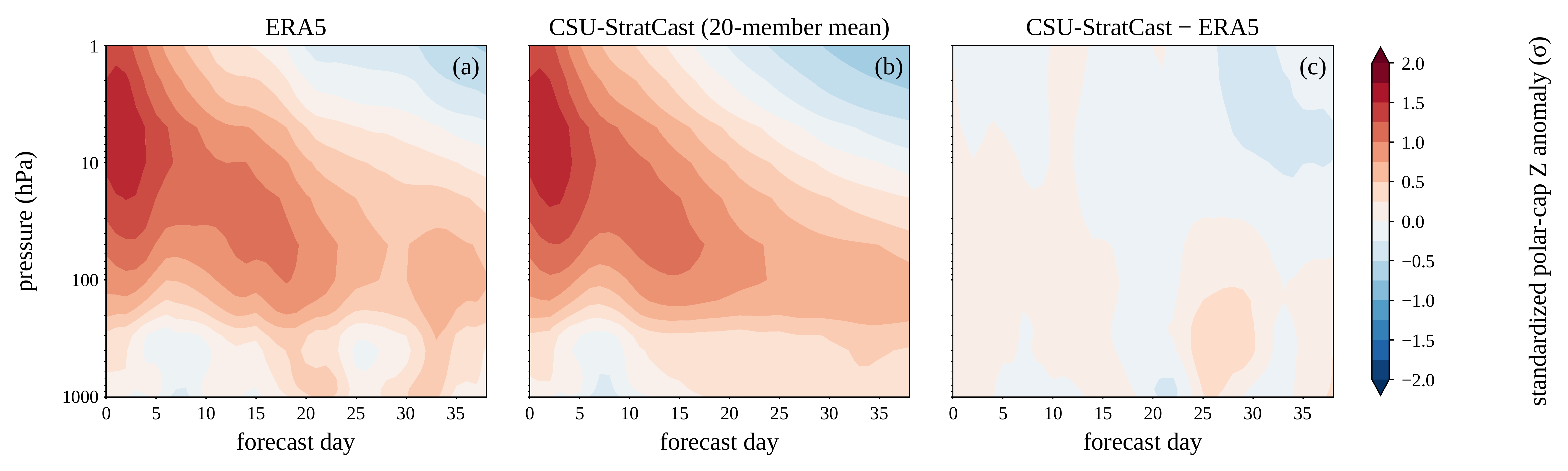}}
\caption{Composite standardized polar-cap (60--90$^{\circ}$N) geopotential-height anomaly $\hat{Z}$ in 39-day free forecasts initialized on the observed onset day of the 8 out-of-sample 2018--2026 SSWs: (a) ERA5, (b) CSU-StratCast 20-member ensemble mean, and (c) CSU-StratCast minus ERA5.}
\label{fig:drip_onset}
\end{figure*}

\begin{figure*}[!htbp]
\centerline{\includegraphics[width=0.92\textwidth]{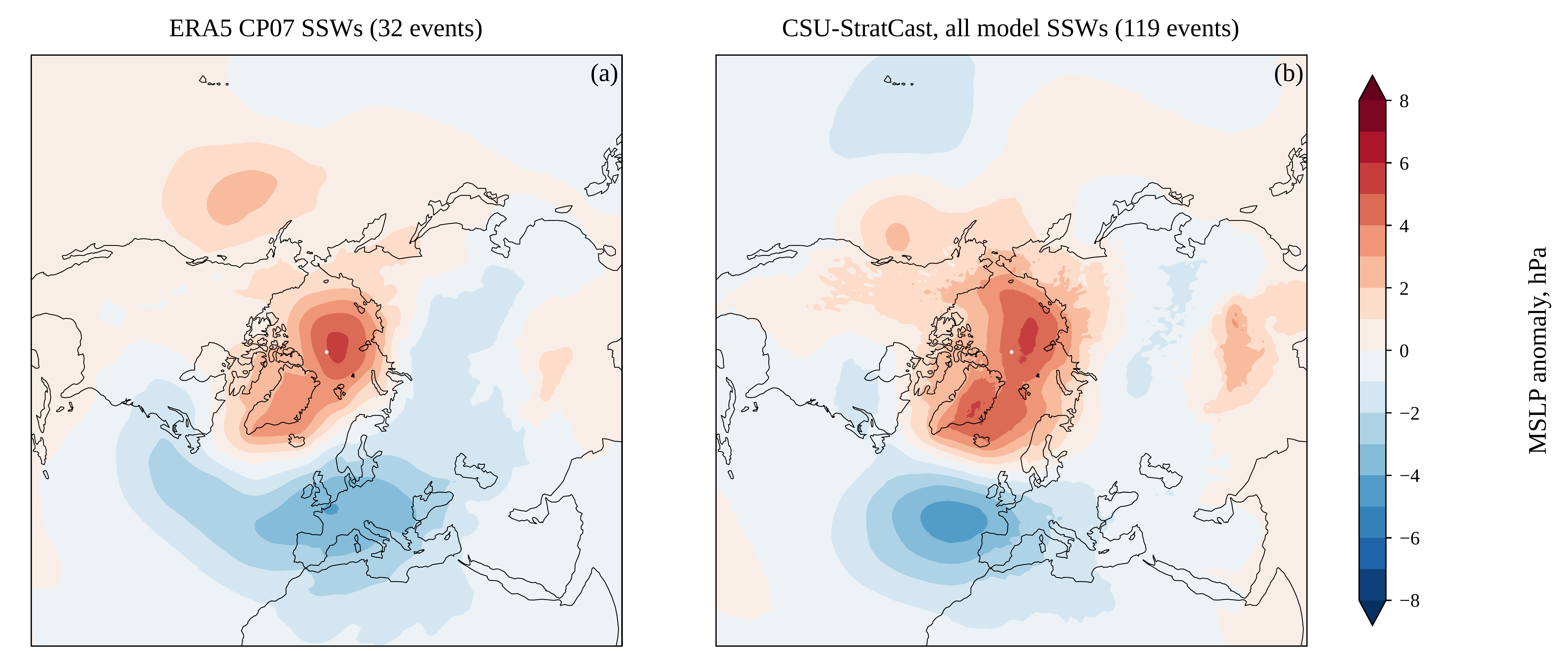}}
\caption{Composite mean sea-level pressure (MSLP) anomaly averaged over days $+5$ to $+25$ after each SSW's own onset (relative to the 1979--2019 ERA5 daily climatology): (a) 32 observed ERA5 SSWs (1980--2026) and (b) 119 spontaneous model SSWs from the 2018--2026 runs whose forecasts span the full days $+5$ to $+25$ window.}
\label{fig:own_surface}
\end{figure*}

Free-running forecasts likewise capture downward propagation into the troposphere and the resulting horizontal surface circulation pattern. In 39-day free runs initialized on the observed onset day of the post-2017 SSWs (Fig.~\ref{fig:drip_onset}), CSU-StratCast tracks the downward descent of positive polar-cap height anomalies from 10~hPa through 100~hPa to the surface, with only small differences from ERA5 across the full forecast window. Independently of observed onset dates, compositing post-onset mean sea-level pressure (MSLP) anomalies over days $+5$ to $+25$ across spontaneous post-2017 model SSWs (Fig.~\ref{fig:own_surface}) recovers the classic negative-NAO pattern, placing positive pressure anomalies over Greenland and the Arctic and negative anomalies across the mid-latitude North Atlantic and western Europe.

Onset-initialized free runs still inherit observed tropospheric initial conditions, and spontaneous events include unforced tropospheric variability. To isolate the causal tropospheric response with fixed tropospheric initial conditions, Appendix~\ref{app:coupling} documents paired SNAPSI stratospheric nudging experiments (Figs.~\ref{fig:nudge}--\ref{fig:case2023_nudge}). Subtracting climatology-nudged controls from ERA5-nudged ensembles isolates a statistically significant downward-propagating negative-NAM signal at 1000~hPa across the post-2017 cases (Fig.~\ref{fig:nudge}a--d). The forced surface response scales linearly with lower-stratospheric penetration at 100~hPa, yielding an unseen coupling efficiency of $\eta = 0.39$ that matches the training period closely (Table~\ref{tab:consistency} and Fig.~\ref{fig:appE_eta}a,b).

Finally, Table~\ref{tab:consistency} tests whether model skill degrades outside the 1979--2017 training record by comparing the eight training-period events against the eight post-2017 events. Across every stage of the SSW sequence, including reversal fractions across leads, upward heat-flux amplitude, dominant zonal wavenumber agreement, and SNAPSI coupling efficiency, every difference between periods lies inside the 5--95\% permutation range. Together with the matching spontaneous SSW life cycles (Figs.~\ref{fig:own_ssw} and~\ref{fig:upper_descent}) and the training-period TEM budgets in Appendix~\ref{app:tem} (Fig.~\ref{fig:appC_tem_train}), this confirms that CSU-StratCast generalizes to unseen winters by capturing the governing wave--mean-flow and coupling dynamics.

\begin{table}[!htbp]
\centering
\caption{Consistency between the 8 training-period events (2004--2013) and the 8 strictly out-of-sample post-2017 events (2018--2026), with the 5--95\% sampling range of their difference (training minus unseen) from a 20,000-iteration permutation test. Heat-flux ratios are geometric means tested on a logarithmic scale. Coupling efficiency $\eta$ includes the September 2019 Southern Hemisphere SNAPSI event in the unseen group ($n=9$).}
\label{tab:consistency}
\small
\begin{tabular}{lccc}
\toprule
Metric & Training ($n=8$) & Unseen 2018--2026 ($n=8$) & 5--95\% permutation range \\
\midrule
Reversing fraction, $-14$~d init & 0.41 & 0.42 & $-0.26$ to $+0.24$ \\
Reversing fraction, $-9$~d init & 0.79 & 0.74 & $-0.20$ to $+0.21$ \\
Reversing fraction, $-4$~d init & 1.00 & 0.78 & $-0.22$ to $+0.22$ \\
\addlinespace
100~hPa heat flux ratio, $-4$~d init, week 1 & 1.01 & 1.04 & $-0.06$ to $+0.06$ \\
100~hPa heat flux ratio, $-14$~d init, week 1 & 0.98 & 0.99 & $-0.07$ to $+0.07$ \\
100~hPa heat flux ratio, $-14$~d init, week 2 & 0.81 & 0.74 & $-0.33$ to $+0.32$ \\
\addlinespace
Dominant wavenumber match, $-14$~d, week 1 & 1.00 & 1.00 & $0.00$ to $0.00$ \\
Dominant wavenumber match, $-14$~d, week 2 & 0.75 & 1.00 & $-0.25$ to $+0.25$ \\
\addlinespace
SNAPSI coupling efficiency $\eta$ & 0.34 & 0.39 ($n=9$) & $-0.12$ to $+0.13$ \\
\bottomrule
\end{tabular}
\end{table}

\subsection{Case study: Member-level dynamics and coupling of the February 2023 SSW}
\label{sec:res_case2023}
\noindent To examine how second-week ensemble spread and downward coupling unfold in an individual out-of-sample event, we turn to the major SSW of 16 February 2023, a wave-1 vortex displacement six years after the training cutoff. In ERA5, sustained upward wave-1 heat flux at 100~hPa decelerated the polar vortex rapidly over the week before onset while wave-2 forcing stayed weak. Reversal began near the stratopause, with 1~hPa easterlies leading 10~hPa by two days as the polar stratosphere warmed sharply.

\begin{figure*}[!htbp]
\centerline{\includegraphics[width=1\textwidth]{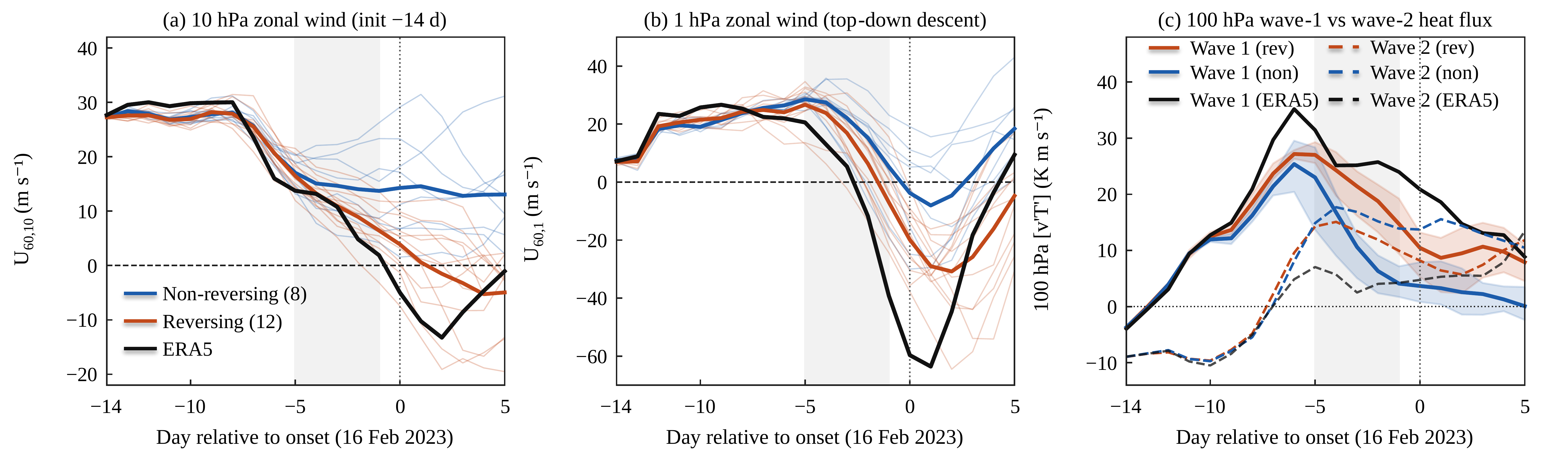}}
\caption{Member-level evolution of the 16 February 2023 SSW initialized 14 days before onset (2 February 2023), split into 12 reversing ($U_{60,10} < 0$ within $\pm 5$~days) and 8 non-reversing members alongside ERA5. Thin lines show individual members, thick lines show group means, the dotted line marks onset, and grey shading marks days $-5$ to $-1$. (a) $U_{60,10}$, (b) 1~hPa zonal wind at 60$^{\circ}$N ($U_{60,1}$), and (c) 100~hPa wave-1 ($\pm 1$ SE shading) and wave-2 eddy heat flux (45--75$^{\circ}$N).}
\label{fig:case2023_ts}
\end{figure*}

In CSU-StratCast, the $-9$ and $-4$-day ensembles reverse unanimously with accurate timing. From $-14$~days on 2 February, the ensemble splits almost evenly between reversing and non-reversing members (Fig.~\ref{fig:case2023_ts}). Over the first eight forecast days, both groups follow nearly identical trajectories, building up 100~hPa wave-1 heat flux and decelerating the vortex together (Fig.~\ref{fig:case2023_ts}a,c). Divergence begins during days $-5$ to $-1$, shaded in Fig.~\ref{fig:case2023_ts}: while ERA5 maintains strong wave-1 forcing through onset, the non-reversing members lose wave-1 heat flux prematurely and put excess amplitude into wave~2, whereas the reversing members sustain wave-1 heat flux several times stronger while keeping wave~2 suppressed.

This contrast in upper-level wave drag determines whether the breakdown penetrates into the middle stratosphere. In the reversing group, 1~hPa zonal winds turn easterly ahead of 10~hPa, reproducing the observed top-down descent of the zero-wind line (Fig.~\ref{fig:case2023_ts}a,b). In the non-reversing group, 1~hPa winds dip only briefly below zero before rebounding strongly, leaving 10~hPa winds stalled in moderate westerlies.

\begin{figure*}[!htbp]
\centerline{\includegraphics[width=0.92\textwidth]{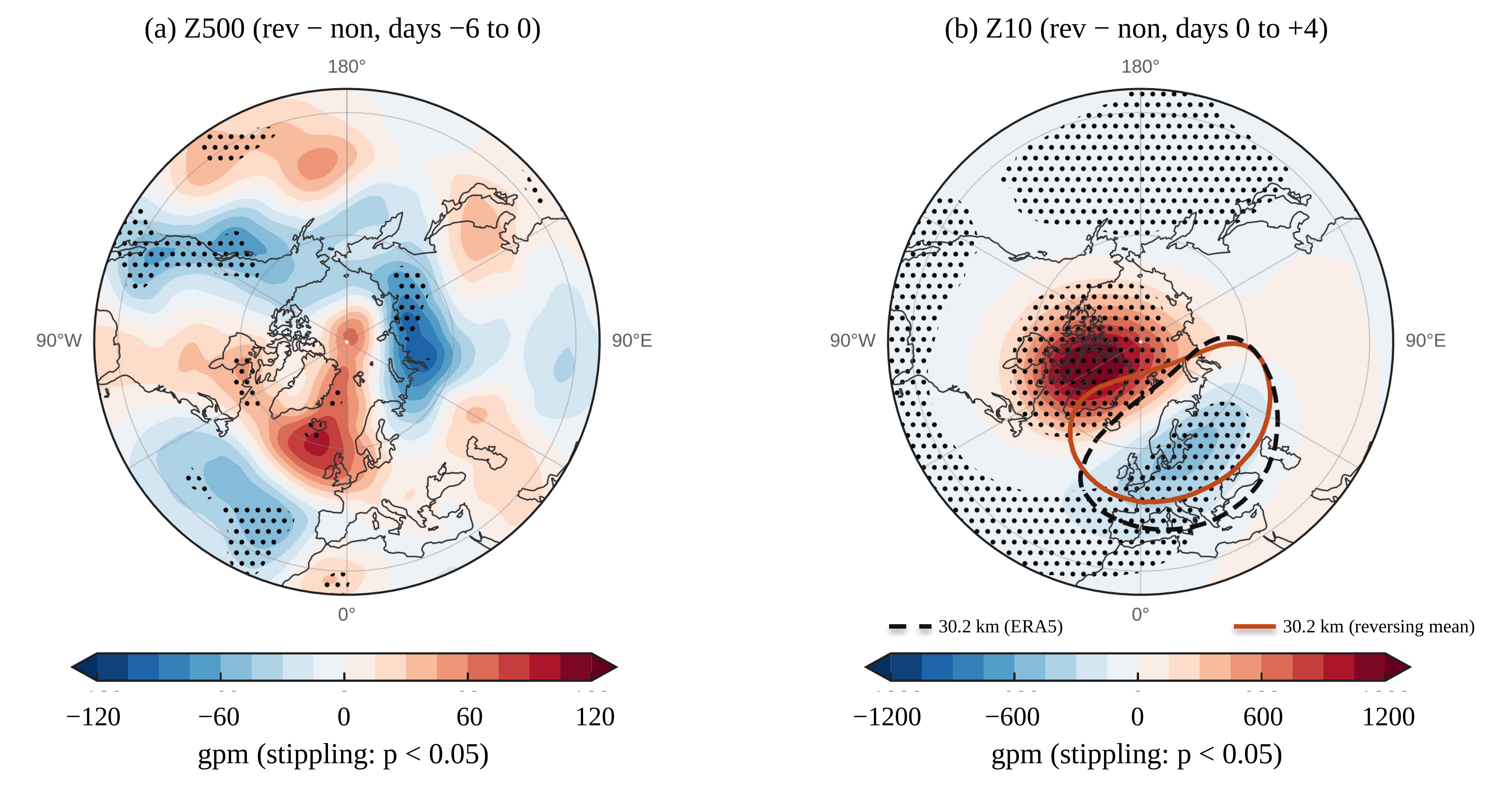}}
\caption{Reversing minus non-reversing geopotential-height differences in the $-14$-day forecast of the 16 February 2023 SSW (20--90$^{\circ}$N; stippling marks $p < 0.05$, two-sample $t$-test). (a) 500~hPa height difference averaged over days $-6$ to $0$. (b) 10~hPa height difference averaged over days $0$ to $+4$, with the 30.2~km vortex contour for the reversing mean (orange) and ERA5 (dashed black).}
\label{fig:case2023_maps}
\end{figure*}

Fig.~\ref{fig:case2023_maps} links this divergence to synoptic structure in the troposphere and stratosphere. During days $-6$ to $0$, the 500~hPa height difference between reversing and non-reversing members forms a planetary wave-1 dipole, with a statistically significant high-latitude ridge over the North Atlantic and Norwegian Sea paired with a trough over northern Siberia (Fig.~\ref{fig:case2023_maps}a). This mid-tropospheric ridge--trough structure sustains the upward wave-1 flux in Fig.~\ref{fig:case2023_ts}c and is absent in the non-reversing members. In the stratosphere over days $0$ to $+4$ (Fig.~\ref{fig:case2023_maps}b), the reversing members displace the 10~hPa polar vortex off the pole toward northern Eurasia opposite a broad Arctic and Canadian ridge. The 30.2~km contour of the reversing mean closely matches the position and shape of the observed ERA5 vortex, and most model SSWs matched to this event classify as displacements.

Other post-2017 cases confirm that two-week ensemble spread tracks each event's dominant planetary wave. In the January 2021 wave-1 displacement, reversing and non-reversing members at $-14$~days likewise separate almost entirely in 100~hPa wave-1 heat flux. In the February 2018 wave-2 split, member separation at $-14$~days comes from wave~2 instead, preceded by a stronger mid-tropospheric wave-2 pulse and a ridge over Alaska and the Northeast Pacific.

In the paired 50-member SNAPSI nudging test for February 2023 (Appendix~\ref{app:coupling}, Fig.~\ref{fig:case2023_nudge}), initialized on 29 January, relaxing the stratosphere shifts the ensemble-mean 1000~hPa polar-cap anomaly significantly toward a negative NAM over days 15--44 even though the single-winter ERA5 anomaly was slightly negative. Nearly half of the nudged members still produce negative 1000~hPa anomalies, placing ERA5 well inside the model's tropospheric spread \citep{hitchcock2022snapsi}.

\section{Discussion}
\label{sec:discussion}
\noindent Evaluating CSU-StratCast across the post-2017 SSWs shows that a global ensemble AI weather model trained on 1979--2017 ERA5 reproduces the full dynamical sequence of major warmings in free-running forecasts. Across unseen winters, forecasts anticipate vortex reversals up to two weeks ahead, reproduce synoptic 850~K PV evolution during both splits and displacements, and satisfy a closed QG TEM momentum balance across 5--100~hPa while matching ERA5's upper-stratospheric residual from omitted non-QG momentum fluxes and implicit gravity-wave drag. Free-running integrations also generate spontaneous SSWs that replicate the observed multi-week life cycle: pre-onset wave buildup and post-onset wave shutdown, top-down easterly descent from 1~hPa, realistic split fractions, downward polar-cap propagation to the surface, and the negative-NAO sea-level pressure pattern. Performance on 2018--2026 matches the 2004--2013 training period across every diagnostic in Table~\ref{tab:consistency}, showing that the model generalizes to unseen winters through consistent wave--mean-flow dynamics.

Analyzing individual ensemble members clarifies how the model represents different SSW pathways and why predictability varies across events. At two-week lead, composite diagnostics understate second-week wave forcing because averaging mixes reversing and non-reversing trajectories. Separating members initialized from the same state removes that blur and shows that vortex breakdown inside CSU-StratCast is governed by resolved wave drag and residual circulation, with near-zero TEM residuals, following each event's planetary-wave geometry. In the wave-1 displacements of February 2023 and January 2021, member spread hinges on whether a mid-tropospheric ridge--trough dipole sustains upward wave-1 heat flux long enough to trigger top-down reversal from 1~hPa to 10~hPa. In the February 2018 wave-2 split, member spread tracks a second-week wave-2 burst preceded by a North Pacific ridge instead. These results show that a single global model can generate both tropospheric precursors and stratospheric responses across distinct wave-1 and wave-2 regimes, complementing perfect-troposphere studies with regional stratospheric models \citep{tao2026fmcast}.

Free-running integrations capture downward stratosphere--troposphere coupling from onset-initialized descent to the negative-NAO surface pattern after spontaneous model SSWs. Paired SNAPSI nudging experiments (Appendix~\ref{app:coupling}) complement these runs by holding tropospheric initial conditions fixed: across the unseen cases, relaxing 1--50~hPa drives a statistically significant negative-NAM surface shift that scales linearly with 100~hPa penetration, confirming that the surface response tracks lower-stratospheric coupling strength.

\section{Limitations}
\label{sec:limitations}
\noindent Predictability at 14-day lead remains limited by second-week tropospheric wave forcing, where composite 100~hPa heat flux and 10~hPa deceleration fall below ERA5 (Table~\ref{tab:consistency} and Fig.~\ref{fig:tem}). Marginal events whose $U_{60,10}$ barely crosses zero, specifically 16 January 2024 and 28 November 2025, also stay sensitive to small wind biases even at 4-day lead.

On the dynamical side, the meridional momentum-flux term in EP-flux divergence carries elevated grid-scale noise compared with ERA5, with roughly double the ERA5 grid-scale RMS in CSU-StratCast, while the eddy heat-flux term matches ERA5 closely. Without $5^{\circ}$ latitudinal smoothing, narrow streaks appear in EP-flux divergence, so momentum budgets are evaluated on scales of $5^{\circ}$ and larger, as documented by the EP-flux scale decomposition in Appendix~\ref{app:tem} (Fig.~\ref{fig:appC_tem_scale}). Synoptic 850~K PV maps likewise use 150-km Gaussian smoothing to suppress grid-scale derivative noise.

Because CSU-StratCast does not predict vertical velocity $\omega$, momentum budgets are diagnosed with the standard QG TEM form, which closes well over 5--100~hPa at extratropical latitudes while leaving non-QG vertical eddy momentum-flux convergence ($-\partial\overline{u'\omega'}/\partial p$), nonlinear advection, and subgrid gravity-wave drag inside the residual $\bar{X}$. Our ERA5 consistency check using 37-level $\omega$ and model-level parameterized drag confirms that these omitted non-QG terms explain most of the 1--100~hPa QG residual while parameterized gravity-wave drag contributes to the remaining 1--2~hPa balance. Explicitly closing the full primitive-equation budget inside the model itself would require prognostic $\omega$ and finer upper-stratospheric vertical resolution.

Because major SSWs occur roughly six times per decade, the post-2017 out-of-sample record contains eight observed Northern Hemisphere events, which limits statistical power for comparing rarer subtypes such as vortex splits or Southern Hemisphere warmings. Over the 2018--2026 period, global-mean upper-stratospheric temperature drift under true calendar-year conditioning remains within $0.7$~K at 1~hPa and $0.15$~K at 10~hPa. However, because the temporal conditioning encodes year linearly, extrapolating more than 15--20 years beyond the training record without retraining could introduce systematic temperature drift.

\section{Conclusion and future work}
\label{sec:conclusion}
\noindent We evaluated CSU-StratCast, an 18-level global ensemble AI weather model trained on 1979--2017 ERA5, on all eight post-2017 Northern Hemisphere SSWs (2018--2026) alongside eight training-period events (2004--2013). In free-running forecasts across the unseen winters, the model captures vortex reversals up to two weeks ahead, reproduces synoptic 850~K PV vortex splitting and displacement, closes the QG TEM momentum balance across 5--100~hPa while matching ERA5's upper-stratospheric residual at 1--2~hPa, generates spontaneous SSWs with top-down easterly descent from 1~hPa, and reproduces downward polar-cap propagation and the negative-NAO surface pattern with no degradation relative to the training period. Supplementary SNAPSI nudging experiments in Appendix~\ref{app:coupling} confirm a statistically significant causal surface response when tropospheric initial conditions are controlled. On the February 2023 SSW, member-level diagnostics show that two-week reversal skill hinges on whether a mid-tropospheric wave-1 dipole sustains upward wave-1 heat flux long enough to initiate top-down reversal from 1~hPa to 10~hPa.

Because CSU-StratCast is a general-purpose weather model, future work can adapt it specifically for SSW prediction. Targeted fine-tuning on wintertime high-latitude wave forcing and vortex-breakdown periods, paired with longer multi-step rollout training, could sharpen second-week wave propagation and improve skill on marginal events. Additional work will test small-scale loss regularization to damp grid-scale momentum-flux noise, add prognostic vertical velocity and finer upper-stratospheric levels to close the full TEM budget up to the stratopause, benchmark the nudged downward-coupling amplitude against physics-based SNAPSI ensembles, and apply the model to stratospheric teleconnections such as the Quasi-Biennial Oscillation.

\section*{Data availability}
\noindent ERA5 reanalysis data are available from the Copernicus Climate Change Service Climate Data Store (\url{https://cds.climate.copernicus.eu}). Processed diagnostic outputs supporting the findings of this study will be made publicly available upon publication.

\section*{Code availability}
\noindent Analysis scripts and model inference code will be made available in a public repository upon publication.

\section*{Acknowledgments}
\noindent This research was supported by Colorado State University and Nanook Research LLC.

\section*{Author contributions}
\noindent H.C. and J.T. conceived the study. T.X. performed the model training, experiments, and analysis under the supervision of H.C. W.N. guided the dynamical analysis methodology and provided project funding and computational support, and J.T. and W.N. contributed to interpreting the results and reviewing the manuscript. T.X. wrote the original manuscript, and all authors contributed to the revisions of the paper.

\section*{Competing interests}
\noindent The authors declare no competing interests.

\bibliographystyle{unsrt}
\bibliography{references}

@article{baldwin2021ssw,
  author = {Baldwin, Mark P. and Ayarzag{\"u}ena, Blanca and Birner, Thomas and Butchart, Neal and Butler, Amy H. and Charlton-Perez, Andrew J. and Domeisen, Daniela I. V. and Garfinkel, Chaim I. and Garny, Hella and Gerber, Edwin P. and Hegglin, Michaela I. and Langematz, Ulrike and Pedatella, Nicholas M.},
  title = {Sudden Stratospheric Warmings},
  journal = {Reviews of Geophysics},
  year = {2021},
  volume = {59},
  number = {1},
  pages = {e2020RG000708},
  doi = {10.1029/2020rg000708},
  url = {https://doi.org/10.1029/2020rg000708}
}

@article{davis2022limited,
  author = {Davis, N. A. and Richter, J. H. and Glanville, A. A. and Edwards, J. and LaJoie, E.},
  title = {Limited surface impacts of the January 2021 sudden stratospheric warming},
  journal = {Nature Communications},
  year = {2022},
  volume = {13},
  number = {1},
  pages = {1136},
  doi = {10.1038/s41467-022-28836-1},
  url = {https://doi.org/10.1038/s41467-022-28836-1}
}

@article{chwat2022predictable,
  author = {Chwat, Dvir and Garfinkel, Chaim I. and Chen, Wen and Rao, Jian},
  title = {Which Sudden Stratospheric Warming Events Are Most Predictable?},
  journal = {Journal of Geophysical Research: Atmospheres},
  year = {2022},
  volume = {127},
  number = {18},
  pages = {e2022JD037521},
  doi = {10.1029/2022jd037521},
  url = {https://doi.org/10.1029/2022jd037521}
}

@article{hersbach2020era5,
  author = {Hersbach, Hans and Bell, Bill and Berrisford, Paul and Hirahara, Shoji and Hor{\'a}nyi, Andr{\'a}s and Mu{\~n}oz-Sabater, Joaqu{\'i}n and Nicolas, Julien and Peubey, Carole and Radu, Raluca and Schepers, Dinand and Simmons, Adrian and Soci, Cornel and Abdalla, Saleh and Abellan, Xavier and Balsamo, Gianpaolo and Bechtold, Peter and Biavati, Gionata and Bidlot, Jean and Bonavita, Massimo and De Chiara, Giovanna and Dahlgren, Per and Dee, Dick and Diamantakis, Michail and Dragani, Rossana and Flemming, Johannes and Forbes, Richard and Fuentes, Manuel and Geer, Alan and Haimberger, Leo and Healy, Sean and Hogan, Robin J. and H{\'o}lm, El{\'i}as and Janiskov{\'a}, Marta and Keeley, Sarah and Laloyaux, Patrick and Lopez, Philippe and Lupu, Cristina and Radnoti, Gabor and de Rosnay, Patricia and Rozum, Iryna and Vamborg, Freja and Villaume, Sebastien and Th{\'e}paut, Jean-No{\"e}l},
  title = {The {ERA5} global reanalysis},
  journal = {Quarterly Journal of the Royal Meteorological Society},
  year = {2020},
  volume = {146},
  number = {730},
  pages = {1999-2049},
  doi = {10.1002/qj.3803},
  url = {https://doi.org/10.1002/qj.3803}
}

@article{lam2023graphcast, title={Learning skillful medium-range global weather forecasting}, volume={382}, ISSN={1095-9203}, url={http://dx.doi.org/10.1126/science.adi2336}, DOI={10.1126/science.adi2336}, number={6677}, journal={Science}, publisher={American Association for the Advancement of Science (AAAS)}, author={Lam, Remi and Sanchez-Gonzalez, Alvaro and Willson, Matthew and Wirnsberger, Peter and Fortunato, Meire and Alet, Ferran and Ravuri, Suman and Ewalds, Timo and Eaton-Rosen, Zach and Hu, Weihua and Merose, Alexander and Hoyer, Stephan and Holland, George and Vinyals, Oriol and Stott, Jacklynn and Pritzel, Alexander and Mohamed, Shakir and Battaglia, Peter}, year={2023}, month=dec, pages={1416--1421} }

@article{wu2026graphcast, title={Assessing Subseasonal Predictions of Stratosphere-Troposphere Coupling of {GraphCast}}, volume={131}, ISSN={2169-8996}, url={http://dx.doi.org/10.1029/2025JD044852}, DOI={10.1029/2025jd044852}, number={6}, journal={Journal of Geophysical Research: Atmospheres}, publisher={American Geophysical Union (AGU)}, author={Wu, Zheng}, year={2026}, month=mar , pages={e2025JD044852} }

@misc{ecmwfMediumRange,
  author = {{European Centre for Medium-Range Weather Forecasts}},
  title = {Medium-range forecasts},
  howpublished = {ECMWF website},
  url = {https://www.ecmwf.int/en/forecasts/documentation-and-support/medium-range-forecasts},
  note = {Accessed 11 November 2026}
}

@misc{ecmwfForecastRanges,
  author = {{European Centre for Medium-Range Weather Forecasts}},
  title = {About our forecasts},
  howpublished = {ECMWF website},
  url = {https://www.ecmwf.int/en/forecasts/documentation-and-support},
  note = {Accessed 11 November 2026}
}

@misc{tao2026fmcast,
  author = {Tao, Ningning and Xie, Fei and Pan, Baoxiang and Wang, Hongyu and Huang, Han and Qiu, Zhongpu and Gui, Ke and Luo, Jiali and Chen, Xiaosong},
  title = {Efficient Generative {AI} Boosts Probabilistic Forecasting of Sudden Stratospheric Warmings},
  year = {2026},
  archivePrefix = {arXiv},
  eprint = {2510.26376},
  primaryClass = {cs.LG},
  doi = {10.48550/arXiv.2510.26376},
  url = {https://arxiv.org/abs/2510.26376v2},
  note = {arXiv:2510.26376v2, revised 23 February 2026}
}

@misc{schloer2026aifssubs,
  author = {Schloer, Jakob and Tietsche, Steffen and Roberts, Christopher D. and Zampieri, Lorenzo and Lang, Simon and Mertes, Gert and Jones, Gareth and Chantry, Matthew and Vitart, Frederic},
  title = {{AIFS-SUBS}: Extending Data-Driven Forecasting to Sub-Seasonal Timescales},
  year = {2026},
  archivePrefix = {arXiv},
  eprint = {2607.05100},
  primaryClass = {physics.ao-ph},
  doi = {10.48550/arXiv.2607.05100},
  url = {https://arxiv.org/abs/2607.05100},
  note = {arXiv:2607.05100}
}

@misc{lassen2026isca,
  author = {Lassen, Oskar Bohn and Driscoll, Simon and Thomson, Stephen I. and Schemm, Sebastian and Pereira, Francisco C.},
  title = {Investigating Inductive Biases for Machine Learning Emulation of Sudden Stratospheric Warmings in Idealised {Isca} Simulations},
  year = {2026},
  archivePrefix = {arXiv},
  eprint = {2606.18857},
  primaryClass = {cs.LG},
  doi = {10.48550/arXiv.2606.18857},
  url = {https://arxiv.org/abs/2606.18857},
  note = {arXiv:2606.18857}
}

@article{hitchcock2022snapsi,
  author = {Hitchcock, Peter and Butler, Amy and Charlton-Perez, Andrew and Garfinkel, Chaim I. and Stockdale, Tim and Anstey, James and Mitchell, Dann and Domeisen, Daniela I. V. and Wu, Tongwen and Lu, Yixiong and Mastrangelo, Daniele and Malguzzi, Piero and Lin, Hai and Muncaster, Ryan and Merryfield, Bill and Sigmond, Michael and Xiang, Baoqiang and Jia, Liwei and Hyun, Yu-Kyung and Oh, Jiyoung and Specq, Damien and Simpson, Isla R. and Richter, Jadwiga H. and Barton, Cory and Knight, Jeff and Lim, Eun-Pa and Hendon, Harry},
  title = {Stratospheric Nudging And Predictable Surface Impacts ({SNAPSI}): a protocol for investigating the role of stratospheric polar vortex disturbances in subseasonal to seasonal forecasts},
  journal = {Geoscientific Model Development},
  year = {2022},
  volume = {15},
  number = {13},
  pages = {5073--5092},
  doi = {10.5194/gmd-15-5073-2022},
  url = {https://doi.org/10.5194/gmd-15-5073-2022}
}

@article{charlton2007ssw,
  author = {Charlton, Andrew J. and Polvani, Lorenzo M.},
  title = {A New Look at Stratospheric Sudden Warmings. {Part I}: Climatology and Modeling Benchmarks},
  journal = {Journal of Climate},
  year = {2007},
  volume = {20},
  number = {3},
  pages = {449--469},
  doi = {10.1175/JCLI3996.1}
}

@article{chen2023fuxi,
  author = {Chen, Lei and Zhong, Xiaohui and Zhang, Feng and Cheng, Yuan and Xu, Yinghui and Qi, Yuan and Li, Hao},
  title = {{FuXi}: a cascade machine learning forecasting system for 15-day global weather forecast},
  journal = {npj Climate and Atmospheric Science},
  year = {2023},
  volume = {6},
  pages = {190},
  doi = {10.1038/s41612-023-00512-1}
}

@inproceedings{liu2022swinv2,
  author = {Liu, Ze and Hu, Han and Lin, Yutong and Yao, Zhuliang and Xie, Zhenda and Wei, Yixuan and Ning, Jia and Cao, Yue and Zhang, Zheng and Dong, Li and Wei, Furu and Guo, Baining},
  title = {Swin Transformer {V2}: Scaling Up Capacity and Resolution},
  booktitle = {Proceedings of the IEEE/CVF Conference on Computer Vision and Pattern Recognition (CVPR)},
  year = {2022},
  pages = {12009--12019}
}

@inproceedings{perez2018film,
  author = {Perez, Ethan and Strub, Florian and de Vries, Harm and Dumoulin, Vincent and Courville, Aaron},
  title = {{FiLM}: Visual Reasoning with a General Conditioning Layer},
  booktitle = {Proceedings of the AAAI Conference on Artificial Intelligence},
  year = {2018},
  volume = {32},
  number = {1}
}

@misc{lang2024aifscrps,
  author = {Lang, Simon and Alexe, Mihai and Clare, Mariana C. A. and Roberts, Christopher and Adewoyin, Rilwan and Ben Bouall{\`e}gue, Zied and Chantry, Matthew and Dramsch, Jesper and Dueben, Peter D. and Hahner, Sara and Maciel, Pedro and Prieto-Nemesio, Ana and O'Brien, Cathal and Pinault, Florian and Polster, Jan and Raoult, Baudouin and Tietsche, Steffen and Leutbecher, Martin},
  title = {{AIFS-CRPS}: Ensemble forecasting using a model trained with a loss function based on the Continuous Ranked Probability Score},
  year = {2024},
  eprint = {2412.15832},
  archivePrefix = {arXiv},
  note = {arXiv:2412.15832}
}

@article{ferro2014fair,
  author = {Ferro, Christopher A. T.},
  title = {Fair scores for ensemble forecasts},
  journal = {Quarterly Journal of the Royal Meteorological Society},
  year = {2014},
  volume = {140},
  number = {683},
  pages = {1917--1923},
  doi = {10.1002/qj.2270}
}

@article{leutbecher2019ensemble,
  author = {Leutbecher, Martin},
  title = {Ensemble size: How suboptimal is less than infinity?},
  journal = {Quarterly Journal of the Royal Meteorological Society},
  year = {2019},
  volume = {145},
  number = {S1},
  pages = {107--128},
  doi = {10.1002/qj.3387}
}

@book{andrews1987middle,
  author = {Andrews, David G. and Holton, James R. and Leovy, Conway B.},
  title = {Middle Atmosphere Dynamics},
  publisher = {Academic Press},
  address = {Orlando},
  year = {1987}
}

@article{edmon1980ep,
  author = {Edmon, H. J. and Hoskins, B. J. and McIntyre, M. E.},
  title = {{Eliassen--Palm} Cross Sections for the Troposphere},
  journal = {Journal of the Atmospheric Sciences},
  year = {1980},
  volume = {37},
  number = {12},
  pages = {2600--2616},
  doi = {10.1175/1520-0469(1980)037<2600:EPCSFT>2.0.CO;2}
}

@article{polvani2004upward,
  author = {Polvani, Lorenzo M. and Waugh, Darryn W.},
  title = {Upward Wave Activity Flux as a Precursor to Extreme Stratospheric Events and Subsequent Anomalous Surface Weather Regimes},
  journal = {Journal of Climate},
  year = {2004},
  volume = {17},
  number = {18},
  pages = {3548--3554},
  doi = {10.1175/1520-0442(2004)017<3548:UWAFAA>2.0.CO;2}
}

@article{seviour2013split,
  author = {Seviour, William J. M. and Mitchell, Daniel M. and Gray, Lesley J.},
  title = {A practical method to identify displaced and split stratospheric polar vortex events},
  journal = {Geophysical Research Letters},
  year = {2013},
  volume = {40},
  number = {19},
  pages = {5268--5273},
  doi = {10.1002/grl.50927}
}

\clearpage
\appendix
\renewcommand{\thefigure}{\thesection\arabic{figure}}
\renewcommand{\theHfigure}{\thesection\arabic{figure}}
\renewcommand{\thetable}{\thesection\arabic{table}}
\renewcommand{\theHtable}{\thesection\arabic{table}}

\section{CSU-StratCast architecture and training details}
\label{app:model}
\setcounter{figure}{0}
\setcounter{table}{0}

\subsection{Architecture}
\begin{figure*}[!htbp]
\centerline{\includegraphics[width=1\textwidth]{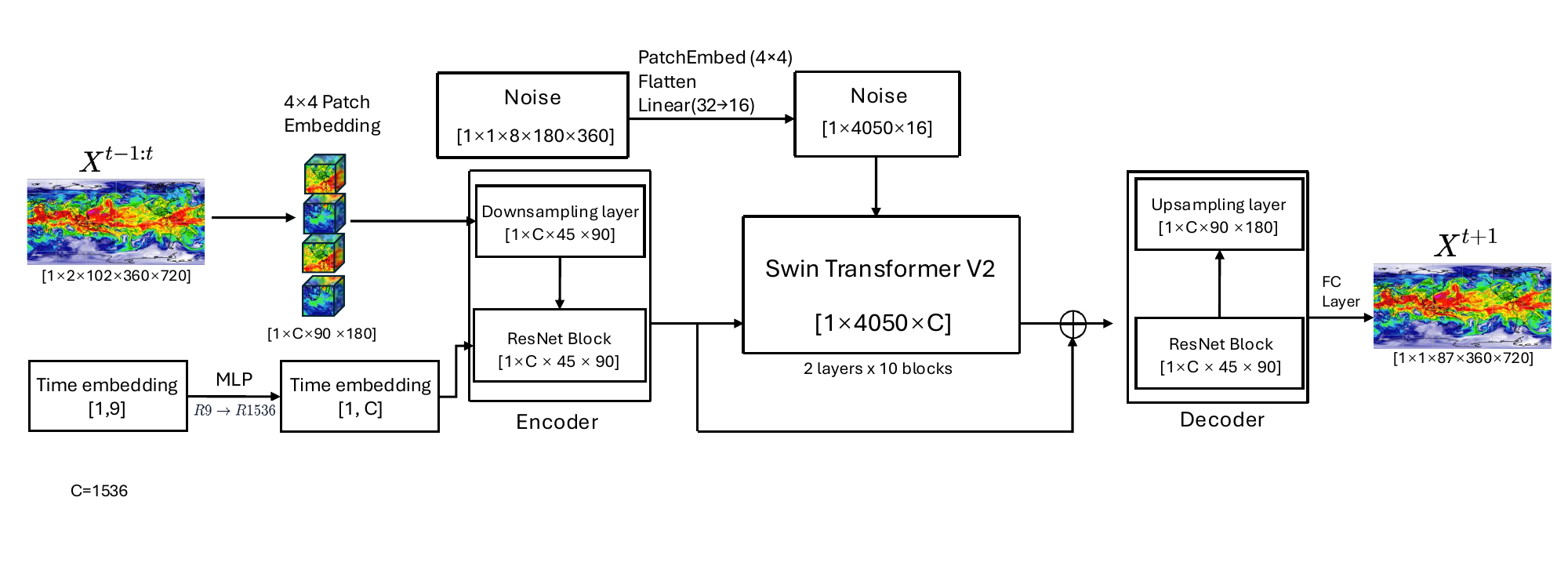}}
\caption{Architecture of CSU-StratCast (adapted from FuXi), including the patch embedding, time-conditioned U-Transformer encoder, noise-conditioned Swin Transformer V2 backbone, decoder, and fully connected output layer.}
\label{fig:model_structure}
\end{figure*}

\noindent CSU-StratCast builds on the FuXi U-Transformer architecture \citep{chen2023fuxi} with $7.62 \times 10^{8}$ trainable parameters on a $0.5^{\circ}$ ($360 \times 720$) grid (Fig.~\ref{fig:model_structure}). Each of the two input frames at $t-6$~h and $t$ contains 102 channels, consisting of 98 state channels, 3 static fields, and TOA insolation as listed in Table~\ref{tab:variables}. These two frames are concatenated along the channel dimension together with target-time insolation at $t+6$~h and embedded by a $4 \times 4$ non-overlapping 2D convolution into $[1, C, 90, 180]$ with $C = 1536$, followed by layer normalization.

The U-Transformer encoder applies a strided $3 \times 3$ convolution with stride 2 to obtain $45 \times 90$ tokens, or 4050 tokens in total, followed by a residual block with group normalization, SiLU activation, periodic longitudinal padding, and zero latitudinal padding. Temporal conditioning encodes fractional day of year $d_k = (n_k - 1 + h_k/24)/365.25$ for $t_k \in \{t-6~\mathrm{h}, t, t+6~\mathrm{h}\}$ via $\sin(2\pi d_k)$, $\cos(2\pi d_k)$, and $(y_k + d_k - 2000)/30$; these nine features are mapped by a two-layer MLP to modulate the residual blocks via FiLM \citep{perez2018film}. The backbone adopts the Swin Transformer V2 architecture used in FuXi \citep{chen2023fuxi,liu2022swinv2}, with two Swin layers of 10 blocks each (20 blocks total, 24 heads, and shifted-window attention on $9 \times 9$ windows). Stochastic perturbations are injected at every 6-h step by drawing an 8-channel Gaussian noise field on a $180 \times 360$ grid, patch-embedding and projecting it to $4050 \times 16$ token features, and conditioning each block through conditional layer normalization; internal Swin Transformer V2 block details follow Chen et al.~\citep{chen2023fuxi} and Liu et al.~\citep{liu2022swinv2}. The decoder combines the backbone output with the encoder skip connection, applies a residual block and transposed convolution back to $90 \times 180$, and projects linearly through a fully connected output layer to the 87 standardized prognostic channels of $X^{t+1}$ on the $360 \times 720$ grid.

\subsection{Training protocol and loss equations}
\noindent Both pre-training and multi-step fine-tuning use AdamW ($\beta_1 = 0.9$, $\beta_2 = 0.95$, weight decay 0.01) in bfloat16 precision with DDP on four NVIDIA H200 GPUs, using four samples per GPU for a global batch size of 16. During one-step pre-training, the learning rate decays from $3\times 10^{-4}$ to $1\times 10^{-5}$, followed by multi-step autoregressive fine-tuning sequentially from 2 to 6 steps at a constant learning rate of $1\times 10^{-7}$ with stopped intermediate gradients and loss evaluated at the final step.

For an $M$-member ensemble $\{\hat{x}_m\}$ and target $x$, the pointwise afCRPS \citep{lang2024aifscrps} is
\begin{equation}
\mathrm{afCRPS} = \frac{1}{M}\sum_{m=1}^{M}|\hat{x}_m - x| - \frac{1-\epsilon}{2M(M-1)}\sum_{\substack{j,k=1 \\ j \neq k}}^{M}|\hat{x}_j - \hat{x}_k|,
\qquad
\epsilon = \frac{1-\alpha}{M},\quad \alpha = 0.95,
\end{equation}
and the total multiscale loss is
\begin{equation}
\mathcal{L} = \sum_{b=1}^{2} w_b \frac{1}{BCHW}\sum_{i=1}^{B}\sum_{c=1}^{C}\sum_{h=1}^{H}\sum_{w=1}^{W} \omega_{\mathrm{lat}}(h)\,\omega_c\,\mathrm{afCRPS}\!\left(\{\hat{x}^{(b)}_{i,m,c,h,w}\}_{m=1}^{M},\,x^{(b)}_{i,c,h,w}\right),
\end{equation}
where $B$ is the batch size, $C = 87$ is the number of predicted channels, $H \times W$ is the $360 \times 720$ latitude--longitude grid, and superscript $(b)$ denotes the two spherical-harmonic bands: a large-scale band with weight $w_1=0.7$, Gaussian damped with $s=273$~km up to total wavenumber 179, and a residual small-scale band with weight $w_2=0.3$. Grid points are weighted by $\omega_{\mathrm{lat}}(h) = \cos\phi_h / (H^{-1}\sum_h \cos\phi_h)$ with equal channel weights $\omega_c = 1$, so levels at or above 50~hPa carry 27.6\% of the loss.

\begin{table}[!htbp]
\centering
\begin{threeparttable}
\caption{Variables used by CSU-StratCast. Upper-air fields are defined on 18 pressure levels\tnote{a}.}
\label{tab:variables}
\renewcommand{\arraystretch}{1.08}
\setlength{\tabcolsep}{6pt}
\small
\begin{tabular}{@{}llll@{}}
\toprule
\textbf{Type} & \textbf{Variable} & \textbf{Abbreviation} & \textbf{Role} \\
\midrule
\multirow[t]{6}{*}{Upper air}
 & Geopotential & Z & Input and predicted \\
 & Temperature & T & Input and predicted \\
 & Zonal wind & U & Input and predicted \\
 & Meridional wind & V & Input and predicted \\
 & Specific humidity, 250--1000~hPa & Q & Input and predicted \\
 & Specific humidity, 1--200~hPa & Q & Input, ERA5 climatology \\
\midrule
\multirow[t]{6}{*}{Single level}
 & 2-m temperature & 2T & Input and predicted \\
 & 2-m dewpoint temperature & 2D & Input and predicted \\
 & 10-m zonal wind & U10 & Input and predicted \\
 & 10-m meridional wind & V10 & Input and predicted \\
 & Mean sea-level pressure & MSL & Input and predicted \\
 & Total column water vapor & TCWV & Input and predicted \\
\midrule
\multirow[t]{2}{*}{Ocean surface}
 & Sea surface temperature & SST & Input, prescribed from ERA5 \\
 & Sea-ice concentration & CI & Input, prescribed from ERA5 \\
\midrule
\multirow[t]{3}{*}{Static}
 & Land--sea mask & LSM & Input \\
 & Soil type & SOIL & Input \\
 & Orography & ORO & Input \\
\midrule
Forcing & TOA insolation & TISR & Input, computed \\
\bottomrule
\end{tabular}
\begin{tablenotes}[flushleft]
\footnotesize
\item[a] 1, 2, 5, 10, 20, 50, 100, 150, 200, 250, 300, 400, 500, 600, 700, 850, 925, and 1000~hPa.
\end{tablenotes}
\end{threeparttable}
\end{table}

\FloatBarrier
\section{Per-event reversal skill and Southern Hemisphere tests}
\label{app:reversal}
\setcounter{figure}{0}
\setcounter{table}{0}
\noindent Fig.~\ref{fig:appB_u1060} illustrates why the two-week reversing-member fractions in Fig.~\ref{fig:reversal}a span a wide range across the post-2017 SSWs, using three contrasting events across the $-14$, $-9$, and $-4$-day initializations. The grey shading in each panel marks the $\pm 5$-day reversal window from days $-5$ to $+5$ around observed onset defined in Section~\ref{sec:diagnostics}; a member counts as reversing when its daily-mean $U_{60,10}$ drops below $0$~m~s$^{-1}$ inside this window. In 1 January 2019 (Fig.~\ref{fig:appB_u1060}a--c) and 4 March 2024 (Fig.~\ref{fig:appB_u1060}d--f), strong wave-1 forcing is already underway two weeks before onset, so 90\% and 95\% of the ensemble reverse inside the $\pm 5$-day window even from $-14$~days, reaching 100\% by $-9$~days. In the 12 February 2018 wave-2 split (Fig.~\ref{fig:appB_u1060}g--i), upward wave activity remains weak during the first week before surging in the second week; ensemble spread is therefore wide at $-14$ and $-9$~days, with 30\% and 45\% reversing, before collapsing tightly onto the observed reversal at $-4$~days at 100\%.

\begin{figure*}[p]
\centerline{\includegraphics[height=0.78\textheight]{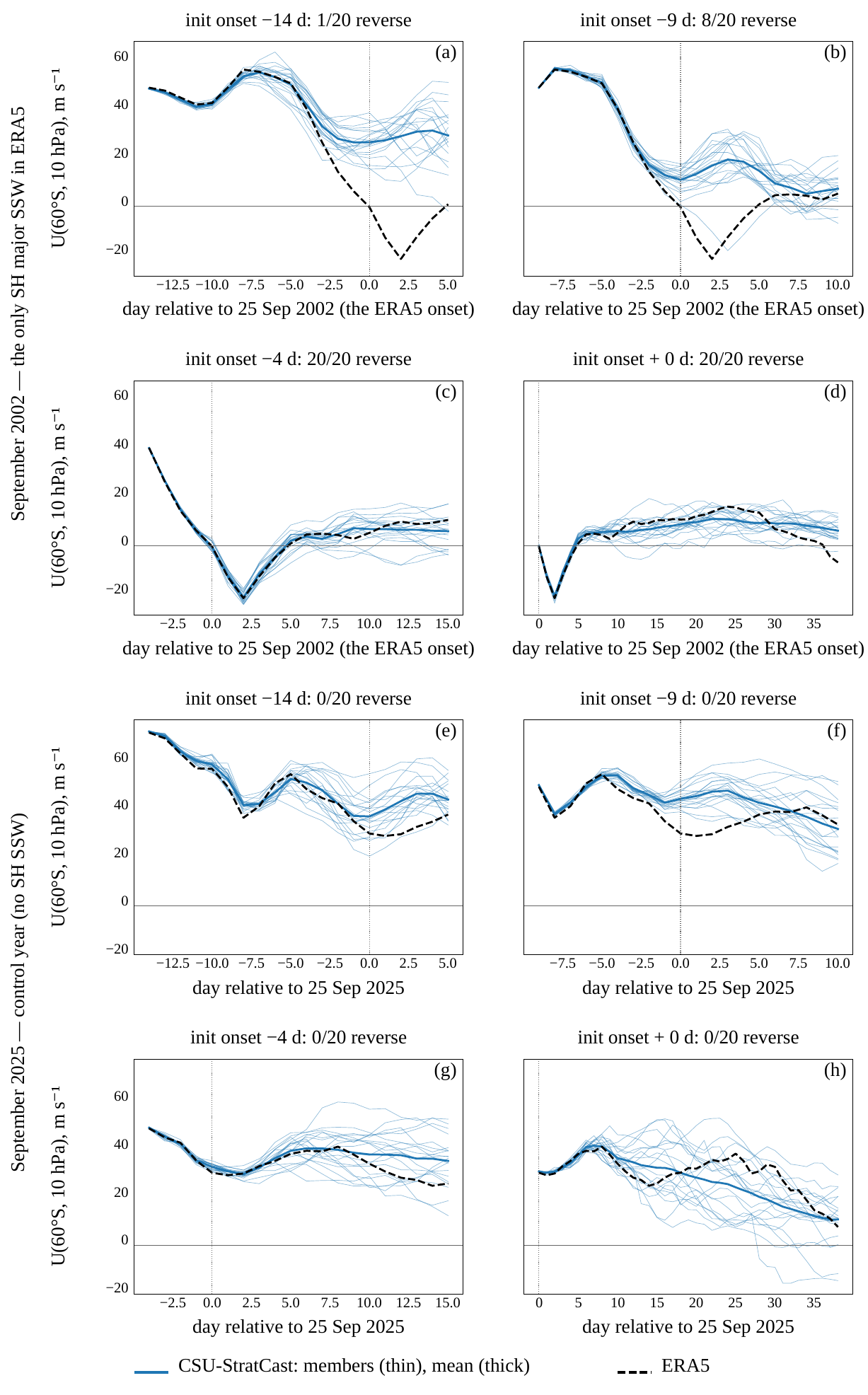}}
\caption{Southern Hemisphere 10~hPa zonal-mean zonal wind at 60$^{\circ}$S across $-14$, $-9$, $-4$, and $+0$-day initializations (20 members, thin blue; ensemble mean, thick blue; ERA5, dashed black). (a--d) The September 2002 Southern Hemisphere major SSW (onset 25 September 2002, training period). (e--h) Null test on the same calendar dates in September 2025 (out-of-sample, no SSW). Panel titles report the number of members crossing below $0$~m~s$^{-1}$ during the forecast; the vertical dotted line marks 25 September.}
\label{fig:appB_sh}
\end{figure*}

Fig.~\ref{fig:appB_sh} evaluates CSU-StratCast in the Southern Hemisphere as a global-domain check. For the September 2002 Southern Hemisphere major SSW, the only major Southern Hemisphere event in ERA5 and inside the training period (Fig.~\ref{fig:appB_sh}a--d), reversing members grow from 1/20 at $-14$~days to 8/20 at $-9$~days and 20/20 at $-4$~days, closely tracking the sharp observed deceleration and post-onset recovery. On the same calendar dates in September 2025, outside the training period when no Southern Hemisphere SSW occurred (Fig.~\ref{fig:appB_sh}e--h), the ensemble remains strongly westerly throughout the 20- and 39-day forecasts with 0/20 false reversals at every lead.

\begin{figure*}[!htbp]
\centerline{\includegraphics[width=0.98\textwidth]{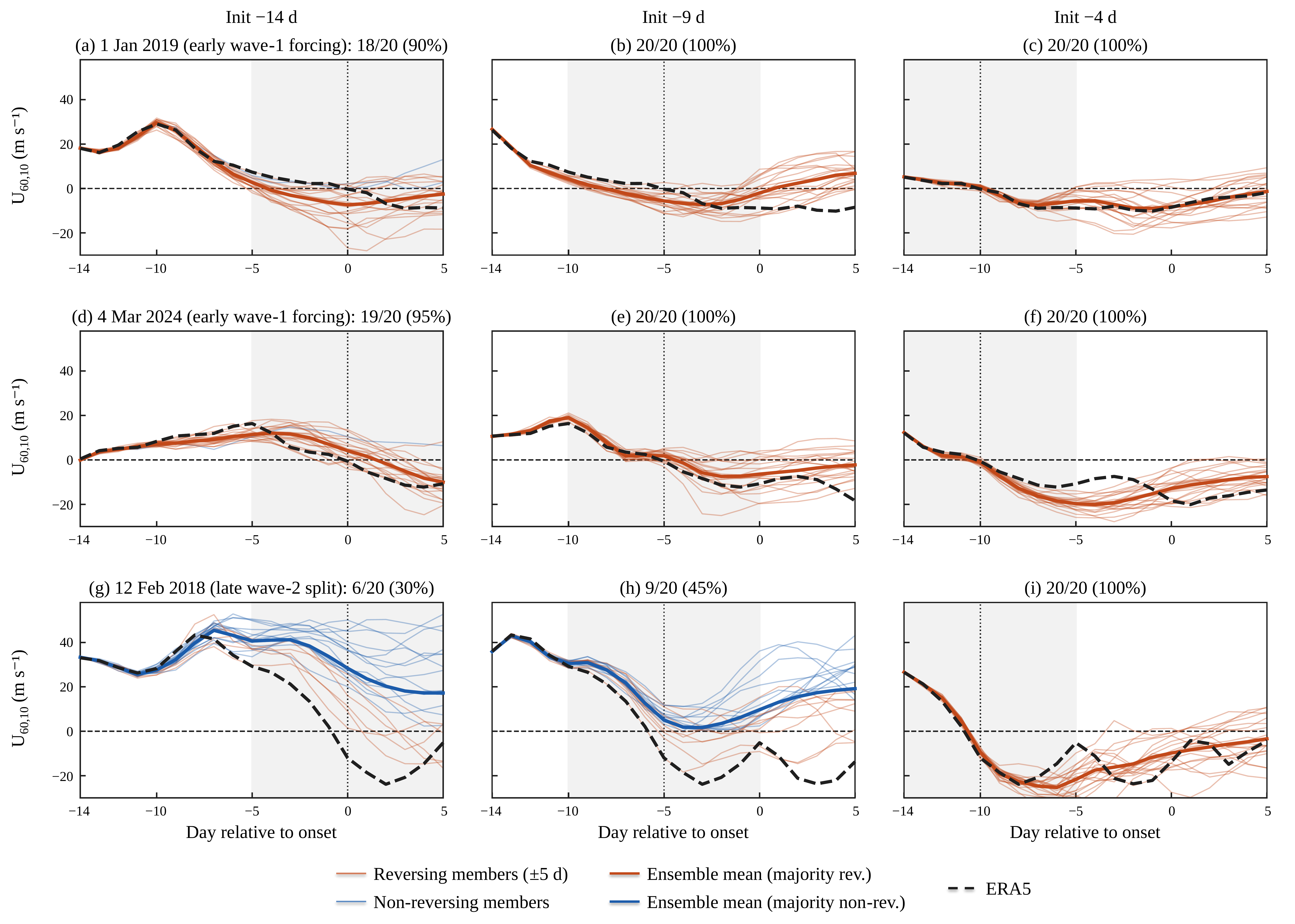}}
\caption{Daily-mean $U_{60,10}$ forecasts across $-14$, $-9$, and $-4$-day leads for three contrasting post-2017 SSWs: (a--c) 1 January 2019 and (d--f) 4 March 2024 (early wave-1 forcing), and (g--i) 12 February 2018 (late wave-2 split). Grey shading marks the $\pm 5$-day reversal window around observed onset (vertical dotted line) used to classify reversing members ($U_{60,10} < 0$~m~s$^{-1}$ within days $-5$ to $+5$); panel titles report the reversing count and fraction out of 20 members.}
\label{fig:appB_u1060}
\end{figure*}

\FloatBarrier
\section{Additional wave-forcing and TEM diagnostics}
\label{app:tem}
\setcounter{figure}{0}
\setcounter{table}{0}
\noindent Fig.~\ref{fig:appC_hf} shows lagged correlations between 500~hPa and 100~hPa eddy heat flux over 45--75$^{\circ}$N across the post-2017 pre-onset SSW and normal-winter runs. For total heat flux (Fig.~\ref{fig:appC_hf}a) as well as zonal wavenumbers 1--3 (Fig.~\ref{fig:appC_hf}b--d), correlations peak at positive lags of 1--4~days, matching the upward propagation timing in ERA5; the ERA5 curve falls within or close to the 10--90\% ensemble spread across all four panels, with only slightly weaker zero-lag correlation in wave~2.

\begin{figure*}[p]
\centering
\includegraphics[height=0.40\textheight]{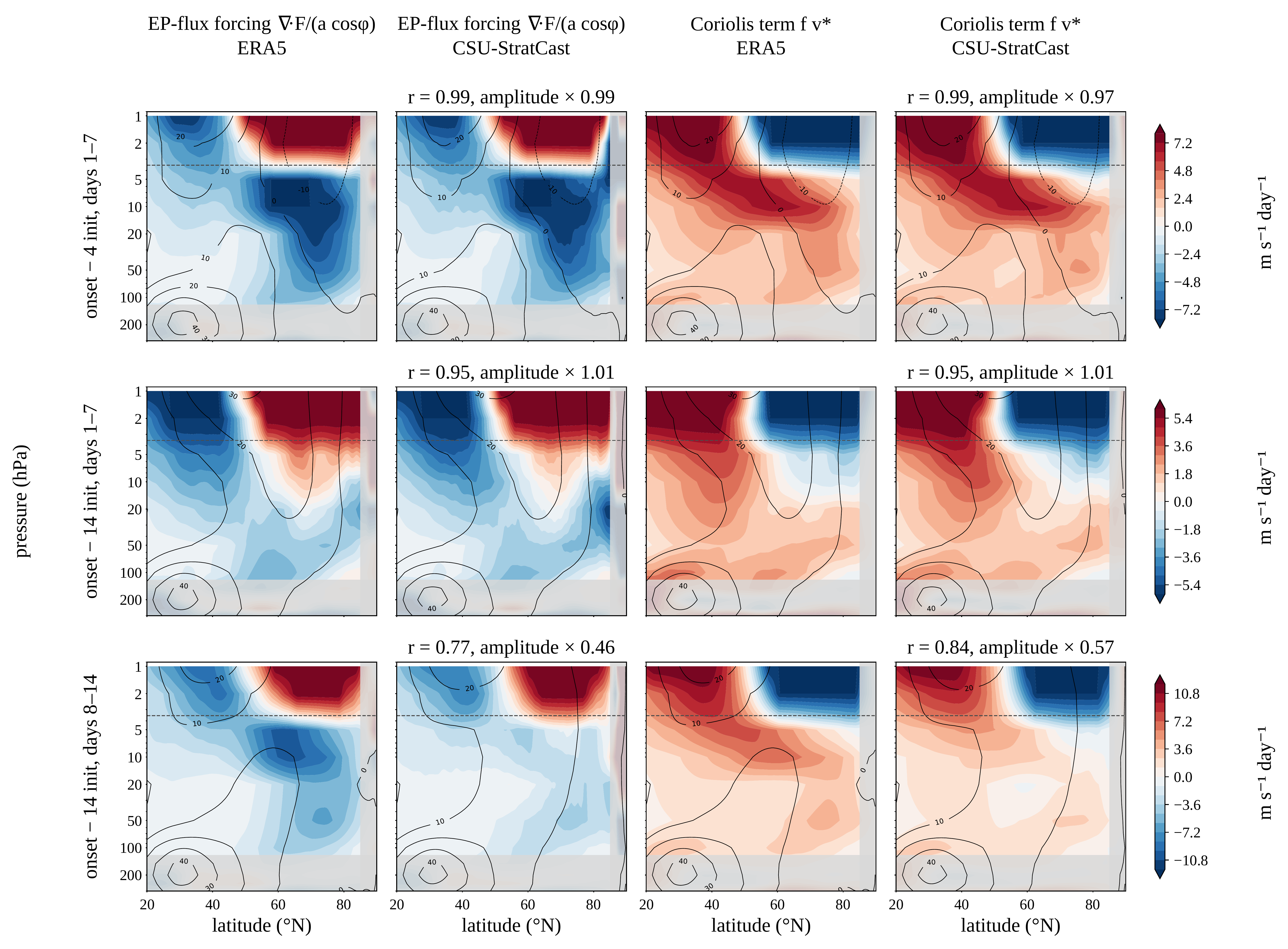}\\[1.6em]
\includegraphics[height=0.40\textheight]{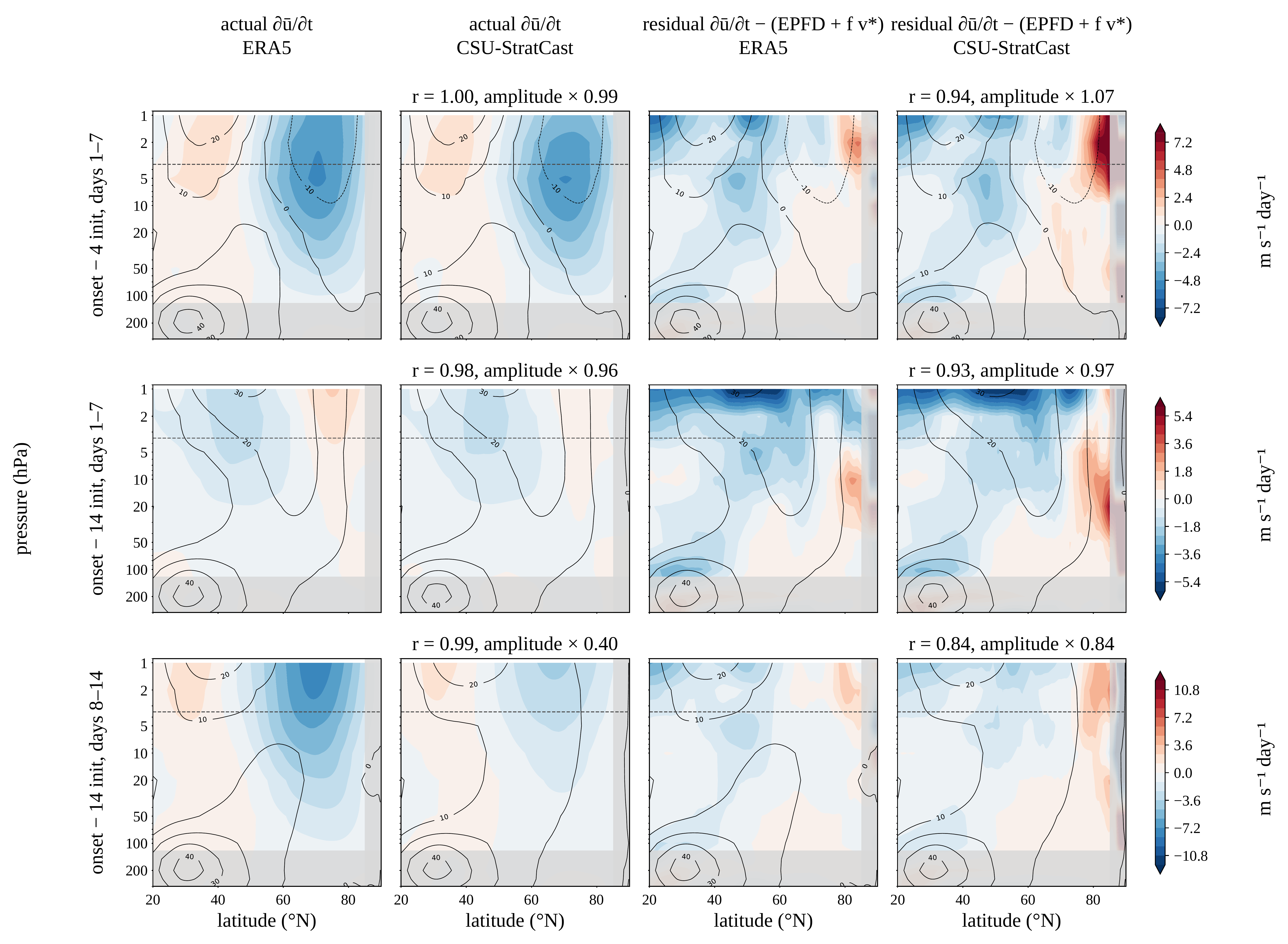}
\caption{As in Fig.~\ref{fig:tem}, but composited over the 8 training-period SSWs (2004--2013). Top block: $5^{\circ}$-smoothed EP-flux divergence and Coriolis torque $f\bar{v}^{*}$; bottom block: zonal-wind tendency $\partial\bar{u}/\partial t$ and budget residual $\partial\bar{u}/\partial t - (\text{EPFD} + f\bar{v}^{*})$, with ERA5 on the left and CSU-StratCast on the right of each column pair across Windows~A--C (top to bottom). Panel headers give pattern correlation $r$ and RMS amplitude ratio over 40--85$^{\circ}$N, 5--100~hPa; contours show $\bar{u}$ (10~m~s$^{-1}$ interval, easterlies dashed); the horizontal dashed line at 3.5~hPa separates 1--2~hPa, and grey bands mark excluded regions.}
\label{fig:appC_tem_train}
\end{figure*}

Fig.~\ref{fig:appC_tem_train} repeats the QG TEM momentum budget and residual of Fig.~\ref{fig:tem} for the eight training-period SSWs (2004--2013). Across all three windows, both the spatial structure and amplitude ratios closely mirror the post-2017 composite: Window~A achieves $r \ge 0.99$ for the three budget terms and $r = 0.94$ for the residual, Window~B reaches $r \ge 0.95$ with a residual correlation of $r = 0.93$, and the training composite shows the same negative stratopause residual at 1--2~hPa and the same ensemble-averaging attenuation in Window~C. This confirms that the momentum balance generalizes without degradation outside the training period.

\begin{figure*}[p]
\centerline{\includegraphics[height=0.78\textheight]{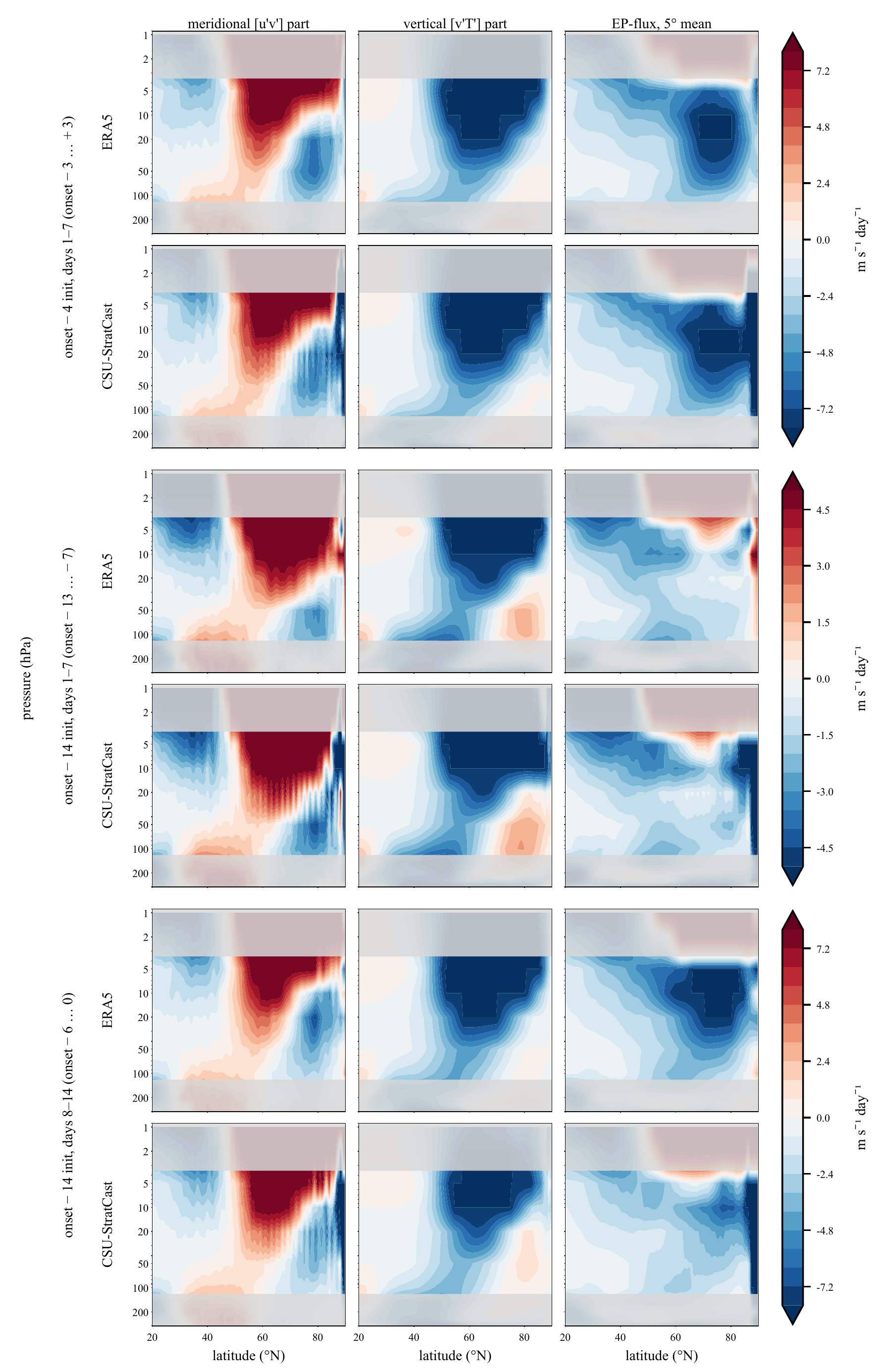}}
\caption{Decomposition of composite EP-flux divergence over the 8 out-of-sample 2018--2026 SSWs. Columns show the unsmoothed meridional momentum-flux contribution ($\overline{u'v'}$), the unsmoothed vertical heat-flux contribution ($\overline{v'T'}$), and the total EP-flux divergence after $5^{\circ}$ latitudinal smoothing. Row pairs compare ERA5 (upper) and CSU-StratCast (lower) across Windows~A--C; grey bands mark 1--2~hPa and levels below 100~hPa excluded from TEM evaluation.}
\label{fig:appC_tem_scale}
\end{figure*}

Fig.~\ref{fig:appC_tem_scale} decomposes the post-2017 composite EP-flux divergence into its unsmoothed meridional momentum-flux component and vertical heat-flux component alongside the $5^{\circ}$-smoothed total. The vertical heat-flux term matches ERA5 smoothly across all three windows, whereas narrow grid-scale latitudinal streaks appear in the unsmoothed meridional momentum-flux term in CSU-StratCast. Applying a $5^{\circ}$ latitudinal running mean removes these grid-scale streaks while preserving the large-scale wave-drag structure, motivating the $5^{\circ}$ smoothing used in Fig.~\ref{fig:tem} and Fig.~\ref{fig:appC_tem_train}.

\begin{figure*}[!htbp]
\centerline{\includegraphics[width=0.78\textwidth]{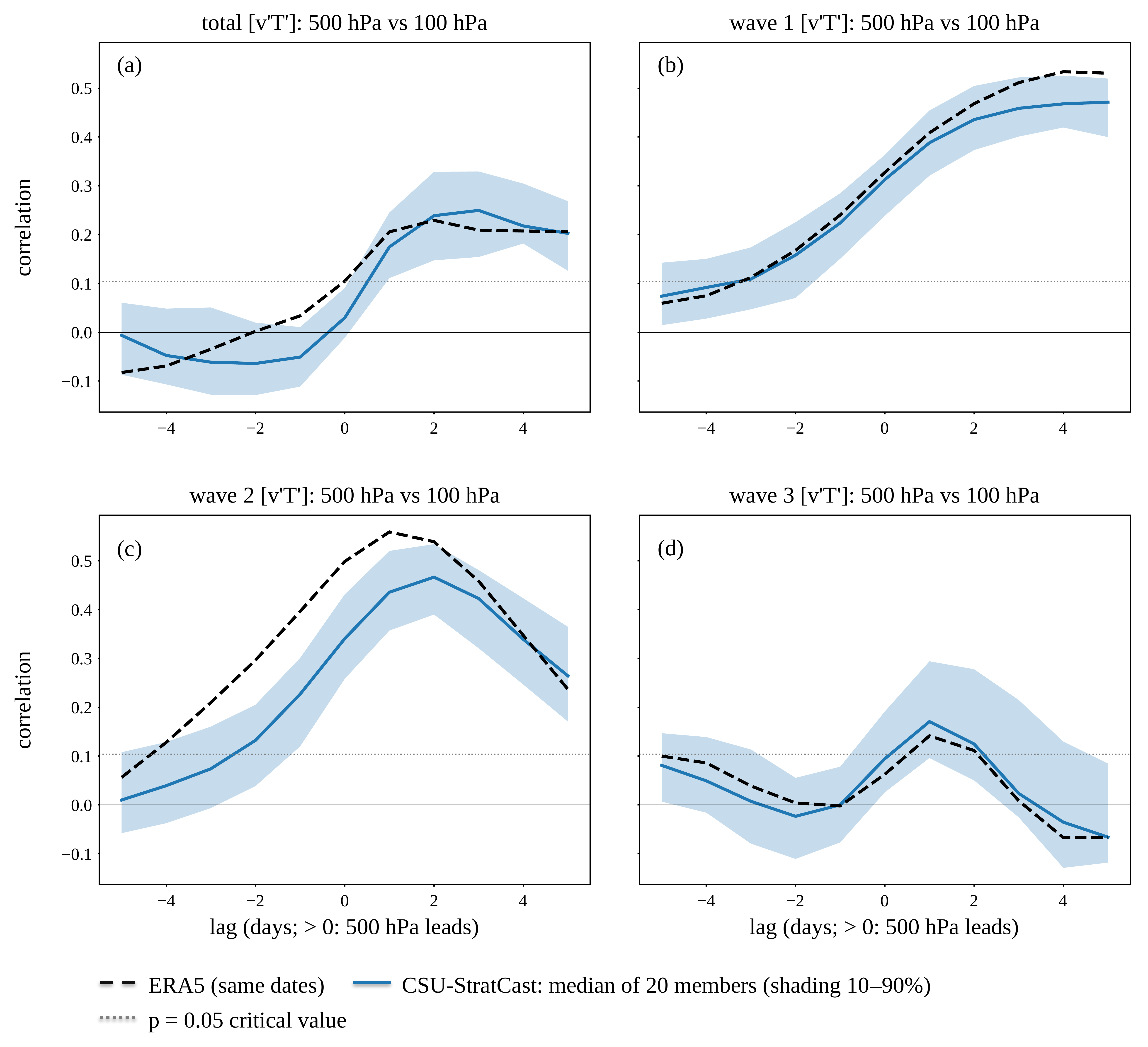}}
\caption{Upward wave propagation in the eight out-of-sample 2018--2026 SSWs: lagged correlation between 500~hPa and 100~hPa eddy heat flux $\overline{v'T'}$ (45--75$^{\circ}$N; positive lags indicate 500~hPa leads 100~hPa) for (a) total heat flux and zonal wavenumbers (b) 1, (c) 2, and (d) 3. Blue lines and shading show the 20-member CSU-StratCast median and 10--90\% range across forecast days 7--11 of the pre-onset SSW and normal-winter runs; dashed black lines show ERA5 on the same dates, and dotted lines mark the $p = 0.05$ threshold.}
\label{fig:appC_hf}
\end{figure*}

\FloatBarrier
\section{Day-15+ sensitivity test for spontaneous model SSWs}
\label{app:own}
\setcounter{figure}{0}
\setcounter{table}{0}
\noindent To test whether the spontaneous model SSWs in Fig.~\ref{fig:own_ssw} arise from internal model dynamics far from the initial state, Fig.~\ref{fig:appD_day15} restricts the composite to events whose first reversal occurs on forecast day~15 or later, giving $n = 293$ across 2004--2017 training SSW and normal-winter forecasts and $n = 250$ across 2018--2026 unseen forecasts. Every stage of the life cycle stays intact across both periods: the 10-day buildup and post-onset shutdown of 100~hPa eddy heat flux, the sharp 10~hPa wind reversal and polar-cap warming (Fig.~\ref{fig:appD_day15}a--c), the 10~hPa TEM balance between EP-flux drag and $f\bar{v}^{*}$ (Fig.~\ref{fig:appD_day15}d--f), and downward polar-cap propagation from 10 to 1000~hPa (Fig.~\ref{fig:appD_day15}g--i). Using the 30.2~km 10~hPa contour area-ratio criterion \citep{seviour2013split}, 37\% of all day-5+ spontaneous events in 2018--2026 and 26\% in 2004--2017 classify as vortex splits (Fig.~\ref{fig:own_ssw}), compared with 31\% and 24\% in the day-15+ subset and 28\% in ERA5.

\begin{figure*}[!htbp]
\centerline{\includegraphics[width=0.95\textwidth]{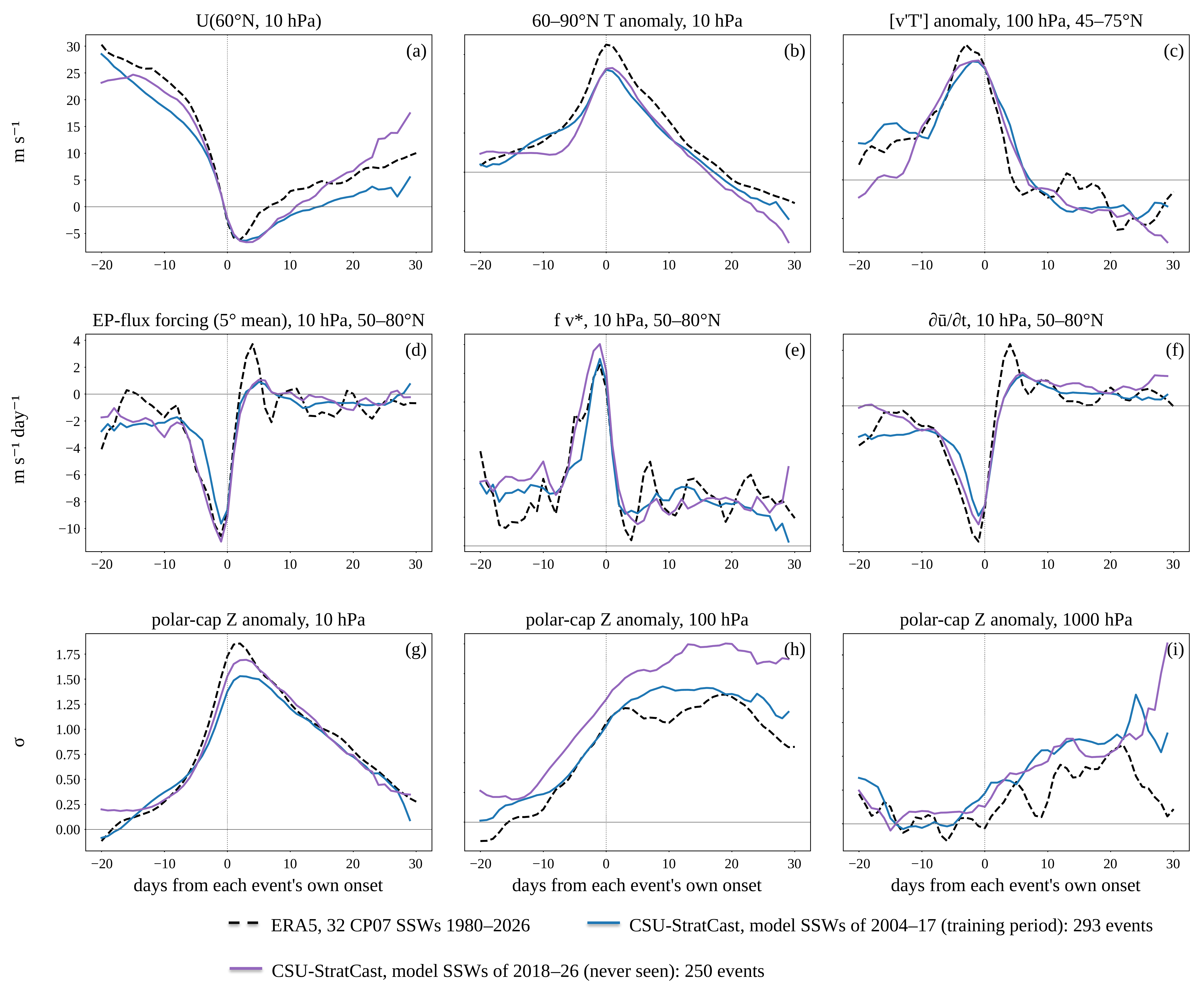}}
\caption{As in Fig.~\ref{fig:own_ssw}, but restricted to spontaneous model SSWs with onset on forecast day~15 or later ($n = 293$ training, $n = 250$ unseen) compared with 32 ERA5 SSWs (1980--2026). (a) $U_{60,10}$, (b) 10~hPa polar-cap temperature anomaly, and (c) 100~hPa eddy heat-flux anomaly; 10~hPa TEM terms: (d) EP-flux forcing, (e) $f\bar{v}^{*}$, and (f) $\partial\bar{u}/\partial t$; standardized polar-cap geopotential-height anomalies $\hat{Z}$ at (g) 10, (h) 100, and (i) 1000~hPa.}
\label{fig:appD_day15}
\end{figure*}

\FloatBarrier
\section{Supplementary causal nudging experiments (SNAPSI)}
\label{app:coupling}
\setcounter{figure}{0}
\setcounter{table}{0}
\noindent This appendix documents the paired SNAPSI stratospheric nudging experiments used to test causal tropospheric forcing with fixed tropospheric initial conditions. Because nudging imposes an idealized relaxation over 1--50~hPa that can induce secondary circulations, these runs are interpreted alongside the unforced free-running results in Figs.~\ref{fig:own_ssw}--\ref{fig:own_surface}.

\begin{figure*}[!htbp]
\centerline{\includegraphics[width=0.82\textwidth]{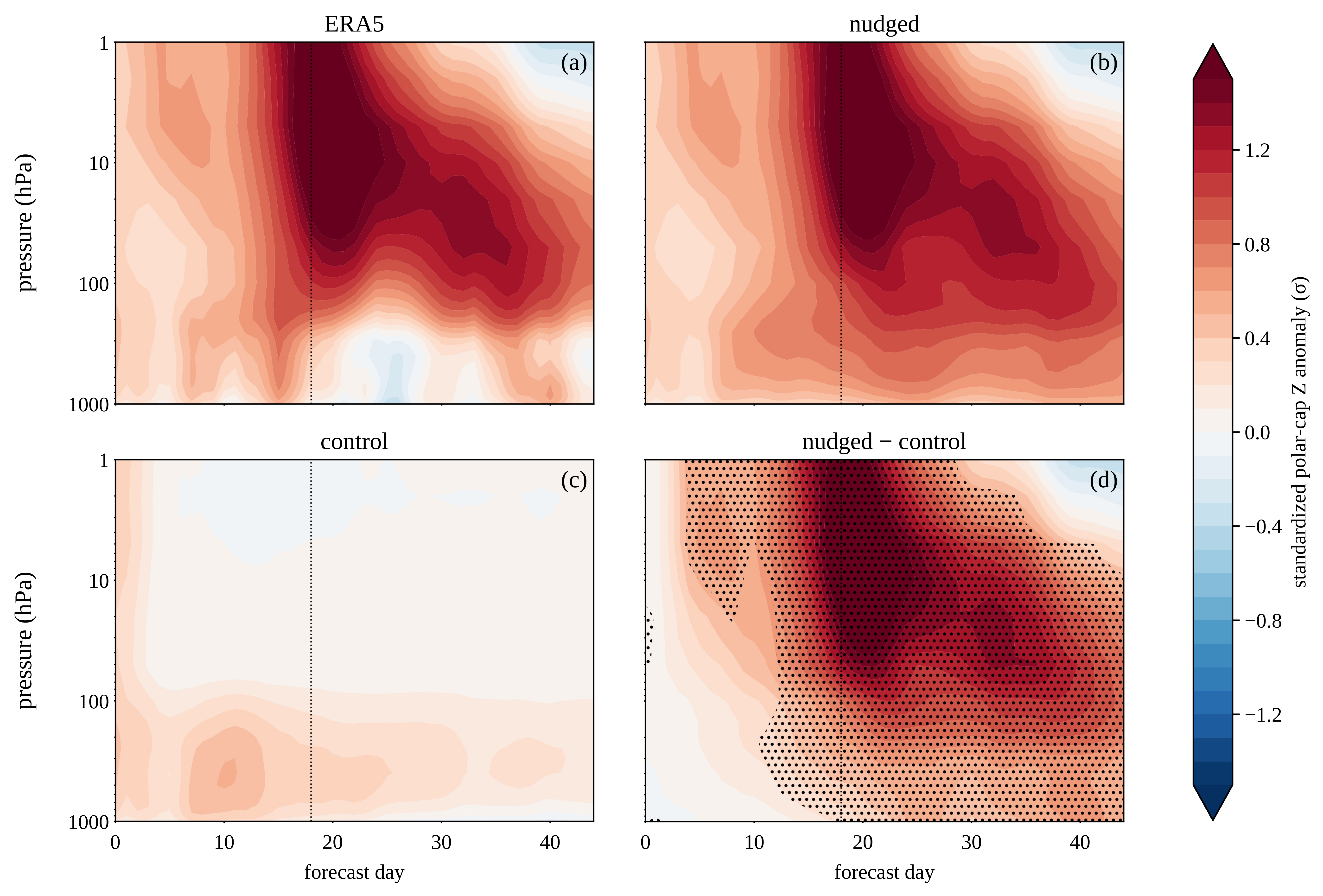}}
\caption{SNAPSI stratospheric nudging composite over the 8 unseen Northern Hemisphere 2018--2026 SSWs (primary $\sim$$-18$-day initializations): standardized polar-cap (60--90$^{\circ}$N) geopotential-height anomaly $\hat{Z}$ in (a) ERA5, (b) nudged (1--50~hPa zonal mean relaxed to ERA5), (c) control (relaxed to ERA5 climatology), and (d) nudged minus control. Ensembles have 50 members (dotted line: onset); stippling in (d) marks $p < 0.05$ across events (one-sample $t$-test).}
\label{fig:nudge}
\end{figure*}

Fig.~\ref{fig:nudge} shows the composite polar-cap geopotential-height response across the primary $\sim$$-18$-day initializations of the eight unseen Northern Hemisphere 2018--2026 SSWs. Relaxing only the zonal mean at 1--50~hPa toward ERA5 reproduces the observed stratospheric evolution in both the nudged layer and the free-running 100~hPa level below it, showing that the model transmits the middle-stratospheric anomaly across the lower stratosphere into the tropopause region (Fig.~\ref{fig:nudge}a,b). While the 8-event ERA5 composite retains visible tropospheric weather fluctuations near the surface, averaging across the 50-member nudged ensembles smooths out random noise and reveals a continuous positive anomaly descending to 1000~hPa. By contrast, relaxing 1--50~hPa to climatology in the control ensemble keeps the stratosphere near zero, and the faint tropospheric anomaly inherited from the initial state fades within the first two weeks (Fig.~\ref{fig:nudge}c). Subtracting control from nudged cancels shared tropospheric initial conditions and isolates a statistically significant ($p < 0.05$) positive polar-cap anomaly descending through 50--100~hPa into a persistent negative-NAM shift at 1000~hPa through day~44, while upper-stratospheric recovery near 1--5~hPa after day~35 also tracks ERA5 (Fig.~\ref{fig:nudge}d).

\begin{figure*}[!htbp]
\centerline{\includegraphics[width=0.98\textwidth]{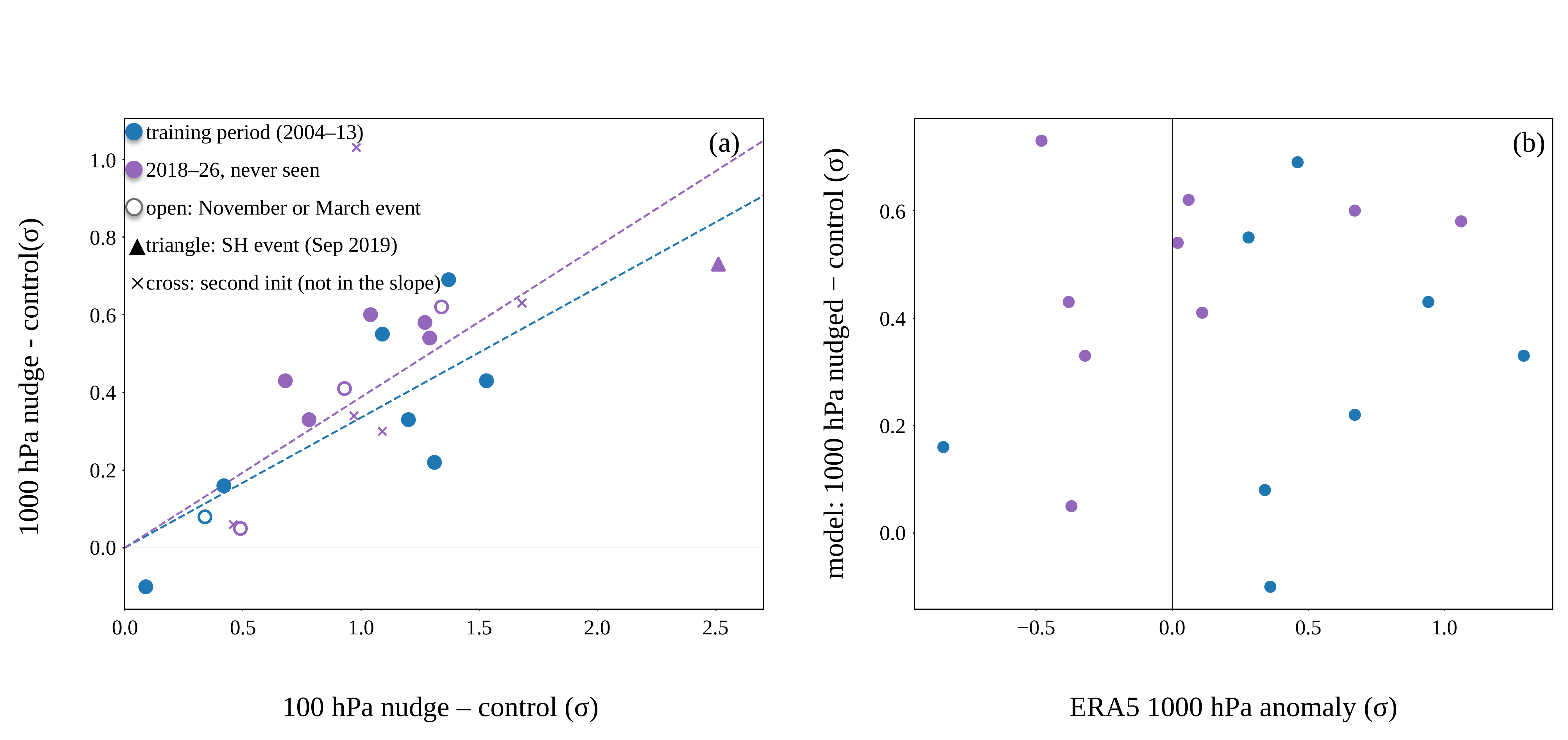}}
\caption{Per-event SNAPSI nudging summary for 2004--2013 training (blue) and 2018--2026 unseen events (purple), averaged over forecast days 15--44 (50 nudged minus 50 control members per point). (a) Forced 1000~hPa polar-cap $\hat{Z}$ response versus free-running 100~hPa $\hat{Z}$ anomaly, with zero-intercept slopes $\eta$ (dashed; $0.39$ unseen, $0.34$ training) fitted to primary $\sim$$-18$-day runs only (filled circles: Dec--Feb; open circles: Nov or Mar; triangle: Sep 2019 SH warming). Crosses show five later second initializations closer to or shortly after onset ($-4$ to $+13$~d; excluded from slopes). (b) Primary-run forced 1000~hPa model response versus the single-realization ERA5 1000~hPa anomaly over the same days.}
\label{fig:appE_eta}
\end{figure*}

Fig.~\ref{fig:appE_eta} summarizes the individual SNAPSI nudging experiments across the 2004--2013 training events in blue and the 2018--2026 unseen events in purple, including the September 2019 Southern Hemisphere warming. Each point averages the 50-member nudged-minus-control polar-cap $\hat{Z}$ difference over forecast days 15--44; for the primary runs started $\sim$18 days before onset while the stratosphere is still undisturbed, days 15--44 correspond roughly to days $-3$ to $+26$ around onset and capture the main post-onset surface response. Fig.~\ref{fig:appE_eta}a plots the forced 1000~hPa response against the nudged-minus-control anomaly at 100~hPa, which evolves freely below the 50~hPa nudging boundary and measures how deeply the imposed warming penetrates into the lower stratosphere. Across both periods, the forced surface response scales nearly linearly with 100~hPa penetration, yielding matching zero-intercept coupling efficiencies of $\eta = 0.39$ for unseen events, with eight of nine individually significant at $p < 0.05$, and $\eta = 0.34$ for training events. Dashed lines are fitted to the primary $\sim$$-18$-day runs only so each event enters once from an undisturbed stratosphere. Midwinter events in December--February (filled circles), shoulder-season events in November or March (open circles), and the September 2019 Southern Hemisphere warming (triangle) all follow this scaling: events with weak penetration to 100~hPa ($\Delta Z_{100} \lesssim 0.5\sigma$), such as March 2026, produce almost no surface response, whereas strongly penetrating events drive clear negative-NAM surface shifts. Five unseen events, namely February 2018, January 2019, September 2019 SH, November 2025, and March 2026, also include a second initialization closer to or shortly after onset, plotted as crosses in Fig.~\ref{fig:appE_eta}a and excluded from the regression fits. These follow the official second SNAPSI start dates for the 2018--2019 cases, from $-4$ to $+13$~days relative to onset or peak warming, and $-4$~days for the 2025--2026 cases. Even though days 15--44 in these later runs sample a later post-onset window, the crosses follow the same 100-to-1000~hPa scaling, confirming that the model's coupling efficiency does not depend on initialization date.

Fig.~\ref{fig:appE_eta}b compares the 50-member forced surface response on the vertical axis against the single-realization ERA5 1000~hPa anomaly over the same days on the horizontal axis for the primary $\sim$$-18$-day initializations. The points show wide horizontal scatter because the vertical axis averages out tropospheric weather noise to isolate the stratosphere-forced shift, whereas the horizontal axis reflects one observed winter containing both stratospheric forcing and unforced tropospheric internal variability. This panel separates the post-2017 events into three regimes. First, February 2018 and January 2021 are strongly coupled events where forced and observed negative-NAM anomalies are both clearly positive. Second, January 2019, February 2023, January and March 2024, November 2025, and the September 2019 Southern Hemisphere warming are strongly penetrating events that show a significant positive forced shift in nudging alongside a weak, near-zero, or negative single-winter ERA5 anomaly. Third, March 2026 is a weakly penetrating event with neither a significant forced response nor a positive observed surface anomaly.

\begin{figure*}[!htbp]
\centerline{\includegraphics[width=0.72\textwidth]{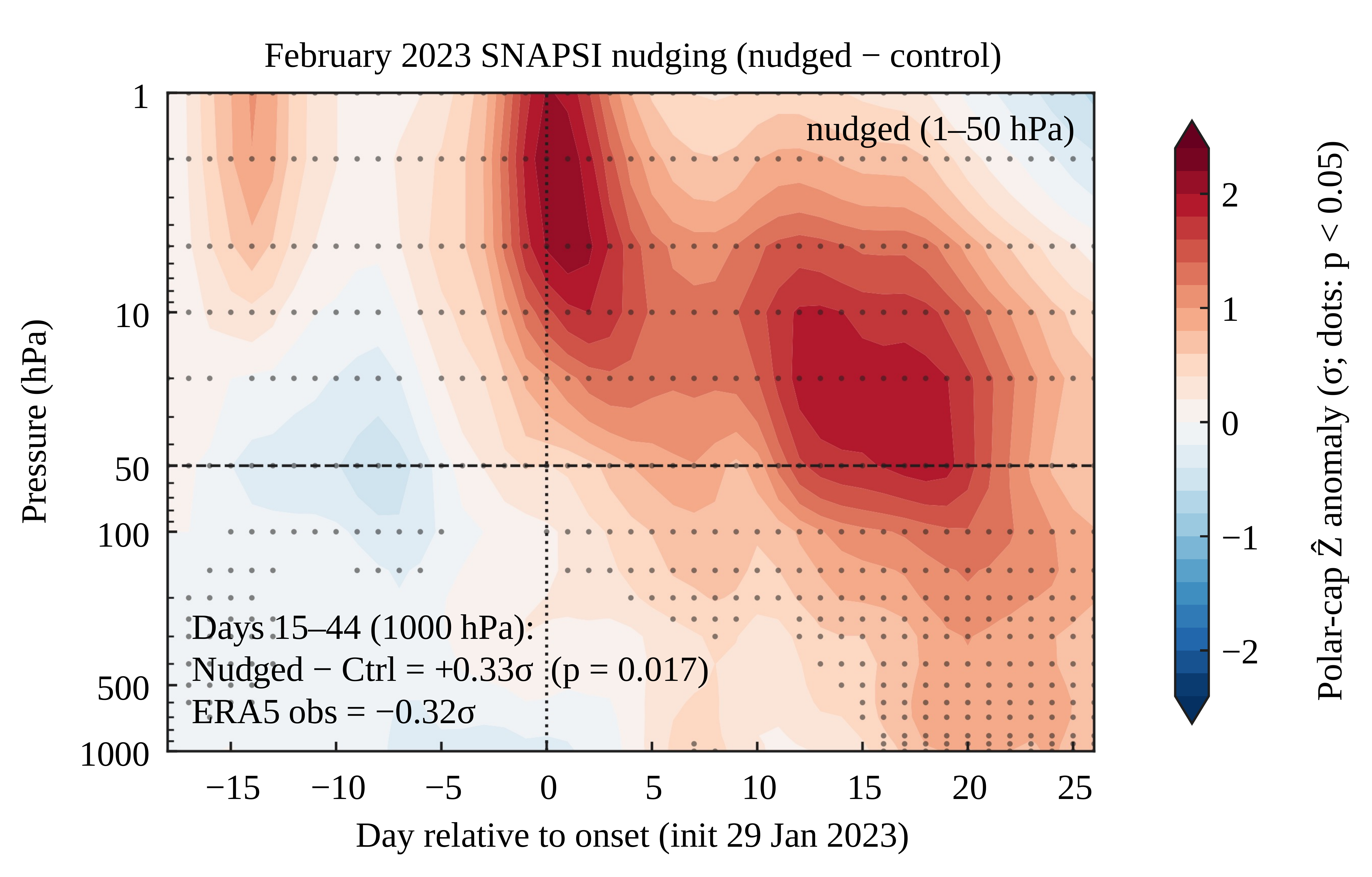}}
\caption{SNAPSI nudging response for the February 2023 SSW (50-member ensembles initialized 29 January 2023, day $-18$). Shading shows nudged-minus-control (ERA5-nudged minus climatology-nudged over 1--50~hPa) standardized polar-cap $\hat{Z}$; dots mark $p < 0.05$ (two-sample $t$-test across members), the dotted line marks onset, and the dashed line marks the 50~hPa nudging boundary. Inset summarizes forecast days 15--44 at 1000~hPa.}
\label{fig:case2023_nudge}
\end{figure*}

Fig.~\ref{fig:case2023_nudge} shows the individual nudging time--height section for the February 2023 case study, using 50-member ensembles initialized on 29 January at day $-18$. Although ERA5 showed a slightly negative 1000~hPa polar-cap anomaly of $-0.32\sigma$ over forecast days 15--44 and the day~$-18$ free ensemble mean did not capture the SSW, subtracting the control run cancels shared tropospheric initial conditions and isolates a statistically significant positive polar-cap anomaly descending through 100~hPa to the surface, with $\Delta Z_{1000} = +0.33\sigma$ ($p = 0.017$). Because this forced shift sits inside wide tropospheric variability, 46\% of the 50 nudged members still produce negative 1000~hPa anomalies that encompass the observed ERA5 value.

\end{document}